%% file: main.tex
\documentclass[aps,prd,unsortedaddress,superscriptaddress,reprint,10pt,nofootinbib,longbibliography,floatfix]{revtex4-2}
\usepackage{amsmath,amssymb,bm,graphicx,booktabs,placeins,longtable}

\usepackage[colorlinks=true,linkcolor=blue,citecolor=blue,urlcolor=blue]{hyperref}
\usepackage{orcidlink}
\usepackage{fontawesome5}
\newcommand{\globaldata}{\href{https://github.com/xkDong/Hadronic-cross-sections-and-VP-factors/releases}{\mbox{\textcolor{black}{\faGithub\,Data}}}}
\newcommand{\sigB}{\sigma^{0}}
\newcommand{\sigD}{\sigma^{\mathrm d}}
\newcommand{\sigO}{\sigma^{\mathrm{obs}}}
\newcommand{\GeV}{\,\mathrm{GeV}}

\newcommand{\bonn}{\affiliation{Helmholtz Institut f\"{u}r Strahlen- und Kernphysik and Cluster of Excellence ``Color meets Flavor'', Universit\"{a}t Bonn, D-53115 Bonn, Germany}}
\newcommand{\bonnbethe}{\affiliation{Bethe Center for Theoretical Physics, Universit\"{a}t Bonn, D-53115 Bonn, Germany}}
\newcommand{\ihep}{\affiliation{Institute of High Energy Physics, Chinese Academy of Sciences, Beijing 100049, China}}
\newcommand{\julich}{\affiliation{Institute for Advanced Simulation (IAS-4) and Cluster of Excellence ``Color meets Flavor'', Forschungszentrum J\"ulich, D-52425 J\"ulich, Germany}}
\newcommand{\ucas}{\affiliation{University of Chinese Academy of Sciences, Beijing 100049, China}}

\input{tables/matched_observables}
\begin{document}
\title{The hadronic $R$ ratio and the timelike vacuum polarization factor in $e^+e^-$ annihilation}
\author{Xiang-Kun Dong\orcidlink{0000-0001-6392-7143}}
 \email{xiangkun@hiskp.uni-bonn.de}
\bonn\bonnbethe

\author{Qi-Ming Li\orcidlink{0009-0004-9425-2678}}
 \email{liqiming@ihep.ac.cn}
\ihep\ucas

\author{Ulf-G. Mei{\ss}ner\orcidlink{0000-0003-1254-442X}}\email{meissner@hiskp.uni-bonn.de}
\bonn\bonnbethe\julich

\author{Chang-Zheng Yuan\orcidlink{0000-0002-1652-6686}}
 \email{yuancz@ihep.ac.cn}
\ihep\ucas
\begin{abstract}
We compile hadronic cross sections from $e^+e^-$ annihilation to reconstruct the total Born $R$ ratio and determine the timelike electromagnetic vacuum polarization factor. The spectrum combines exclusive and inclusive measurements with perturbative QCD at high energies. In the charm region we reconstruct $R$ from open-charm meson measurements, exclusive hidden-charm and charmed-baryon cross sections, and the light-quark continuum. A self-consistent iteration determines both the Born spectrum and the vacuum polarization correction. The tabulated Born cross section and $R$ ratio provide inputs for evaluating the hadronic vacuum polarization contributions to the muon anomalous magnetic moment and the running electromagnetic coupling. The accompanying vacuum polarization factor allows new cross-section measurements to be corrected for this effect.
\end{abstract}
\maketitle

\section{Introduction}
Hadronic cross sections measured in $e^+e^-$ annihilation are essential inputs to precision calculations of the muon anomalous magnetic moment $a_\mu$ and the running electromagnetic coupling $\alpha(Q^2)$. In particular, the leading hadronic vacuum polarization (VP) contribution to $a_\mu$ and the hadronic shift in the electromagnetic coupling at the $Z$ pole can both be determined from the total hadronic cross section through dispersion relations~\cite{Eidelman:1995ny,Hagiwara:2011af,Davier:2019can,Keshavarzi:2018mgv}.

Extracting a Born cross section from an observed cross section requires corrections for initial-state radiation (ISR) and VP. ISR lowers the energy available to the hadronic final state, so its correction depends on the dressed spectrum of the measured channel and the universal QED radiator~\cite{Kuraev:1985hb,Bardin:1989qr,Montagna:1995wp}. The VP correction is common to all one-photon channels, and its determination requires the hadronic Born spectrum over all energies. An updated measurement in one channel can therefore change the factor used to undress other channels at different energies.

Existing dispersive evaluations of the VP factor differ in how they assemble the hadronic spectrum~\cite{Hagiwara:2011af,Davier:2019can,Keshavarzi:2018mgv,Dong:2020tdw,Jegerlehner:2019lxt}.
In this paper, we update the hadronic spectrum using recent low-energy measurements from CMD-3, BaBar, Belle~II, and SND~\cite{CMD-3:2023alj,BABAR:2021cde,BaBar:2022ahi,Belle-II:2024msd,SND:2026svo,SND:2026obp}. BESIII supplies two further inputs, the measurements of the inclusive hadronic $R$ ratio~\cite{BESIII:2021wib} and the inclusive open-charm meson cross sections~\cite{BESIII:2026pgr}. To reconstruct $R$ in the charm region, we compile exclusive cross sections for hidden-charm final states and charmed-baryon pairs and combine their contributions with the open-charm meson and light-quark contributions. The global compilation also includes earlier cross-section data and the inclusive bottom scans from our previous analysis~\cite{Dong:2020tdw}. At high energies, perturbative QCD (pQCD) supplies the continuum. The accompanying tables give the Born spectrum and the VP factor (\globaldata).

\section{Dispersive determination of the VP factor}\label{sec:flow}
For one-photon annihilation at center-of-mass energy $E=\sqrt{s}$, the VP factor $V(s)$ relates the dressed cross section after ISR unfolding to the Born cross section. With $U(s)$ the inverse factor used to remove VP, we have
\begin{equation}
 \sigD(s)=V(s)\sigB(s)~,\qquad U(s)\equiv V(s)^{-1}~.
 \label{eq:convention}
\end{equation}
The renormalized scalar photon vacuum polarization $\Pi$ satisfies $\Pi(0)=0$. Its value $\Pi(s)$ on the upper edge of the timelike cut determines the dressing factor,
\begin{equation}
 V(s)=\frac{1}{|1-\Pi(s)|^2}~.
\end{equation}

The lepton and hadron contributions add to give $\Pi(s)=\Pi_{\rm lep}(s)+\Pi_{\rm had}(s)$. For the lepton contribution we include the one- and two-loop irreducible terms from electrons, muons and taus, using the analytic two-loop result of Refs.~\cite{Kallen:1955fb,Laporta:2024aok}. For the hadronic contribution we normalize the total Born cross section to the pointlike massless muon-pair cross section,
\begin{align}
	R(s)=\frac{\sigB_{\rm had}(s)}{4\pi\alpha^2/(3s)},
\end{align}
with $\alpha=\alpha(0)$ the fine-structure constant. In our sign convention, the optical theorem and the once-subtracted dispersion relation~\cite{Eidelman:1995ny,Hagiwara:2011af} give
\begin{align}
 \operatorname{Im}\Pi_{\rm had}(s)&=-\frac{\alpha}{3}R(s)~,\notag\\
 \Pi_{\rm had}(s)&=-\frac{\alpha s}{3\pi}\int_{4m_\pi^2}^{\infty}
 \frac{R(t)\,dt}{t(t-s-i0)} ~.
 \label{eq:dispersion}
\end{align}
The compilation starts at the charged two-pion threshold. The radiative channel $\pi^0\gamma$ opens below this limit and enters our sum only from its measured coverage (Table~\ref{tab:lowinputs}). 

We treat the five narrow resonances $J/\psi$, $\psi(2S)$ and $\Upsilon(1S,2S,3S)$ explicitly in the dispersion integral. Above the two-pion threshold their contribution to the Born cross section is
\begin{equation}
 \sigma_{\rm nr}(s)=\sum_i
 \frac{12\pi\hat\Gamma_{ee,i}\hat\Gamma_i}
 {(s-\hat M_i^2)^2+\hat M_i^2\hat\Gamma_i^2}~.
 \label{eq:narrow-born}
\end{equation}
Here $\hat M_i$ and $\hat\Gamma_i$ are the mass and total width of the bare (photon-undressed) line shape, and $\hat\Gamma_{ee,i}$ sets its electronic normalization. The hatted parameters follow from matching the dressed photon propagator to the physical resonance inputs as described in Appendix~\ref{app:narrowmatching}.

The continuum and the VP factor must be determined together because most input are dressed cross sections containing VP~\cite{Keshavarzi:2018mgv,Dong:2020tdw}. It is commonly done by iterating between the two until convergence is achieved. At iteration $n$, we use $U^{(n)}$ to undress these dressed measurements and reconstruct the total Born ratio $R^{(n)}$ from the regional inputs of Sec.~\ref{sec:inputs}. Inserting this spectrum in Eq.~\eqref{eq:dispersion} gives $\Pi_{\rm had}^{(n)}$ and the next undressing factor,
\begin{equation}
 U^{(n+1)}(s)=\left|1-\Pi_{\rm lep}(s)-\Pi^{(n)}_{\rm had}(s)\right|^2~.
 \label{eq:iteration}
\end{equation}
At the energies where the input spectrum depends on the VP correction, the maximum relative change in $U$ is below $10^{-8}$ in the final iteration. Appendix~\ref{app:errors} describes how we propagate correlated uncertainties through this solution.

\section{Construction of the hadronic spectrum}\label{sec:inputs}
The spectrum covers seven energy intervals. Below $5\GeV$ the inputs are, successively, an exclusive light-hadron sum, an inclusive continuum and a reconstruction of the charm region. Above $5\GeV$ the inclusive bottom scan separates the four- and five-flavor perturbative regions. A constant-$R$ tail completes the dispersion integral beyond $200\GeV$.

\subsection{$2m_\pi$ to $2\GeV$: exclusive light hadrons}
The low-energy hadronic cross section is reconstructed from 40 exclusive channels, with details given in Appendix~\ref{app:low}. We combine measurements within each final state before summing the channels. The shared branching fractions and overlapping decay modes have been taken into account, see Appendix~\ref{app:bookkeeping}. Table~\ref{tab:lowinputs} lists the measurements and identifies each input as dressed or Born. Appendix~\ref{app:fsr} describes the treatment of final-state radiation (FSR), including the uncertainties assigned when the experimental convention is unclear. Relative to the PDG compilation EXCLSUM~19~\cite{ParticleDataGroup:2022pth}, we include newer measurements of radiative, multipion, kaon, and $n\bar n$ final states~\cite{SND:2025jrb,SND:2026obp,BABAR:2021cde,Belle-II:2024msd,BaBar:2022ahi,Achasov:2024pbk}.

\begin{figure}[!tbp]\centering
\includegraphics[width=\linewidth]{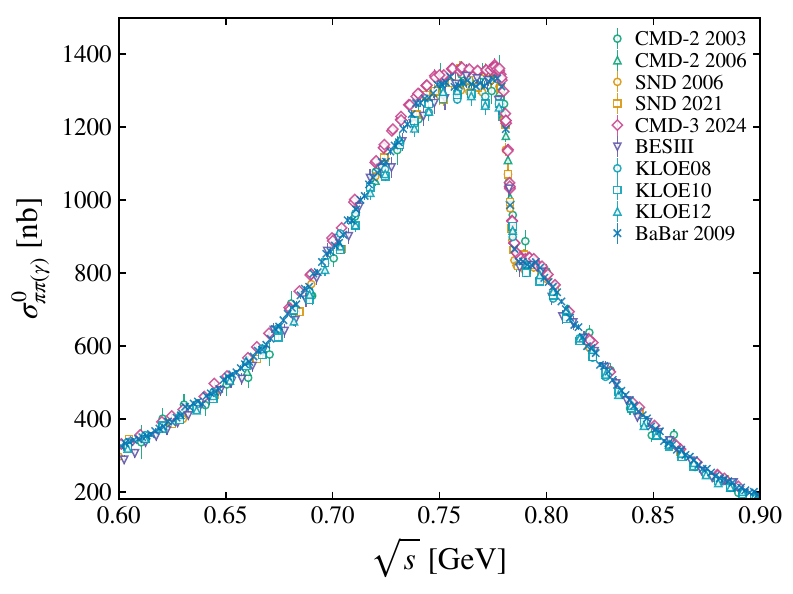}
\caption{Bare $e^+e^-\to\pi^+\pi^-(\gamma)$ cross sections in the $\rho$ region from CMD-2~\cite{CMD-2:2003gqi,CMD-2:2006gxt}, SND~\cite{Achasov:2006vp,SND:2020nwa}, CMD-3~\cite{CMD-3:2023alj}, BESIII~\cite{BESIII:2015equ}, KLOE~\cite{KLOE-2:2017fda}, and BaBar~\cite{BaBar:2009wpw,BaBar:2012bdw}. The KLOE points include the 2018 updates and the BESIII points include the 2021 erratum.}\label{fig:pipirho}
\end{figure}

The $\pi^+\pi^-(\gamma)$ channel dominates the hadronic spectrum near the $\rho$ peak and gives the largest exclusive contribution to $a_\mu^{\rm HVP,LO}$~\cite{Hagiwara:2011af,Keshavarzi:2018mgv}. Earlier Standard Model predictions based on dispersive evaluations of HVP lay significantly below the measured $a_\mu$~\cite{Aoyama:2020ynm,Muong-2:2025xyk,Muong-2:2026qnz}. The magnitude differences across the peak in Fig.~\ref{fig:pipirho} therefore matter for this comparison. CMD-3 measured a larger cross section in this region~\cite{CMD-3:2023alj}. Replacing the earlier two-pion input with its spectrum, CMD-3 found that the predicted $a_\mu$ agreed with the experimental value within one standard deviation~\cite{CMD-3:2023rfe}. The 2026 BaBar analysis separates pions and muons through their angular distributions and finds a two-pion contribution over $0.6<\sqrt{s}<0.8832\GeV$ that lies between the BaBar 2009 and CMD-3 values~\cite{BaBar:2026pic}. Its upward shift relative to BaBar 2009 also reduces the $a_\mu$ discrepancy when the other contributions are held fixed.

For our reference spectrum below $1.2\GeV$, we choose two independent measurements that cover both sides of the $\rho$ peak with complementary techniques: the CMD-3 energy scan and the 2009 BaBar ISR measurement, using the detailed BaBar spectrum published in 2012~\cite{CMD-3:2023alj,BaBar:2009wpw,BaBar:2012bdw}. This choice defines a reference combination. The other spectra in Fig.~\ref{fig:pipirho} serve as comparisons, and the propagated uncertainty carries no additional term for the spread among experiments. We leave the inclusion of the 2026 BaBar spectrum and its correlations with the earlier BaBar measurement to a future update. Appendix~\ref{sec:pipithreshold} describes the extension to the two-pion threshold.

\subsection{$2$ to $3.7\GeV$: inclusive continuum}
A correlated fit to the published KEDR and BESIII measurements determines the light-quark continuum~\cite{KEDR:2018hhr,BESIII:2021wib}. For measurements of the inclusive Born ratio, we fit the sum of the continuum and the five matched narrow states. The $J/\psi$ and $\psi(2S)$ dominate the resonance contribution in this interval. The KEDR measurements quoted as $R_{uds}$ constrain the continuum directly. The dispersion integral includes the fitted continuum between $2$ and $3.7\GeV$ and each analytic resonance once. Appendix~\ref{app:middle} gives the interpolation, boundary conditions and experimental correlations.

\subsection{$3.7$ to $5\GeV$: charm region}
\begin{figure*}[t]
 \centering
 \includegraphics[width=\textwidth]{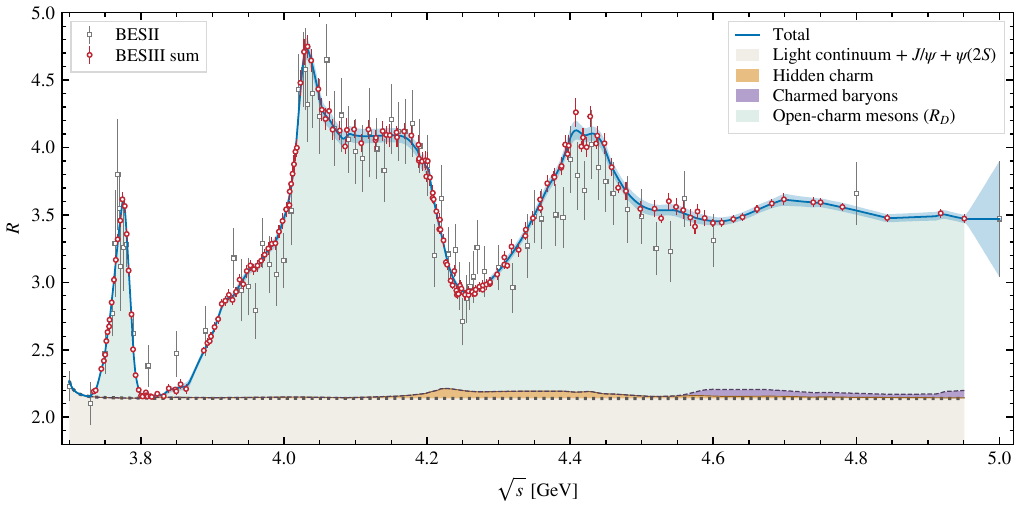}
 \caption{Total Born $R$ in the charm region. The dotted curve gives the light-quark continuum plus the $J/\psi$ and $\psi(2S)$ contributions. Above the baseline, the ochre and violet bands give the hidden-charm and charmed-baryon contributions, respectively. The pale green band gives the open-charm meson contribution $R_D$. The solid curve shows the total after combining repeated measurements with their covariance and smoothing the spectrum, so it can differ slightly from the pointwise sums shown by the circles. The blue band gives the pointwise central 68\% interval. Open red circles give the pointwise sums before smoothing. For the open-charm meson term we use the sum of the neutral and charged $D\bar D$ cross sections at the near-threshold scan points~\cite{Julin:2017jcl,Husken:2024hmi} or the inclusive BESIII $R_D$ at its scan points~\cite{BESIII:2026pgr}. Both sums include the exclusive hidden-charm and charmed-baryon contributions and the light and narrow-resonance background. Their error bars propagate the experimental uncertainties at fixed VP and background. Open gray squares show the BESII scan published in 2002~\cite{BES:2001ckj} and the $5\GeV$ point from the earlier six-point scan~\cite{BES:1999wbx}. Their statistical and systematic errors are added in quadrature.}
 \label{fig:charmRbesii}
\end{figure*}

The charm-region continuum comprises a light-quark continuum fixed at $R_{uds}=2.139$ as in the BESIII analysis~\cite{BESIII:2026pgr}, open-charm mesons, charm baryons and selected hidden-charm final states. Near threshold, the open-charm input includes the exclusive $D\bar D$ measurements of Refs.~\cite{Julin:2017jcl,Husken:2024hmi}. These data and the inclusive BESIII $D$-meson measurement~\cite{BESIII:2026pgr} constrain the same open-charm meson contribution. The exclusive measurements used for the charmed-baryon and hidden-charm contributions are listed in Table~\ref{tab:charminputs}. From the last meson scan point at $4.9509\GeV$ we interpolate the total hadronic $R$ linearly in $E$ to the inclusive $5\GeV$ point from the BESII six-point scan published in 2000~\cite{BES:1999wbx}. Figure~\ref{fig:charmRbesii} compares the reconstructed spectrum with the inclusive BESII scan published in 2002~\cite{BES:2001ckj}. Although the charm channels included in our sum do not exhaust all hadronic final states, the central values of the sum at the BESIII scan points already lie above the nearby BESII measurements of the inclusive $R$ ratio in parts of the scan, particularly around $4.4\GeV$. Appendix~\ref{app:charm} describes how we combine overlapping measurements and account for unmeasured charge modes.

\subsection{$5$ to $10.55852\GeV$: four-flavor continuum}
We join the $5\GeV$ endpoint to the first perturbative point at $5.05\GeV$ and use $R_{udsc}$ up to the open-bottom threshold. We use the massless electromagnetic vector-current coefficients through order $\alpha_s^4$, including the singlet terms~\cite{Baikov:2012zn}, with quark-mass and virtual-heavy-quark corrections from the RHAD prescription~\cite{Harlander:2002ur}. The calculation uses four-loop running with renormalization scale $E$ and three-loop flavor matching. The coupling and mass inputs are given in Appendix~\ref{app:bottom}.

\subsection{$10.55852$ to $11.2062\GeV$: bottom region}
\begin{figure*}[t]
 \centering
 \includegraphics[width=\textwidth]{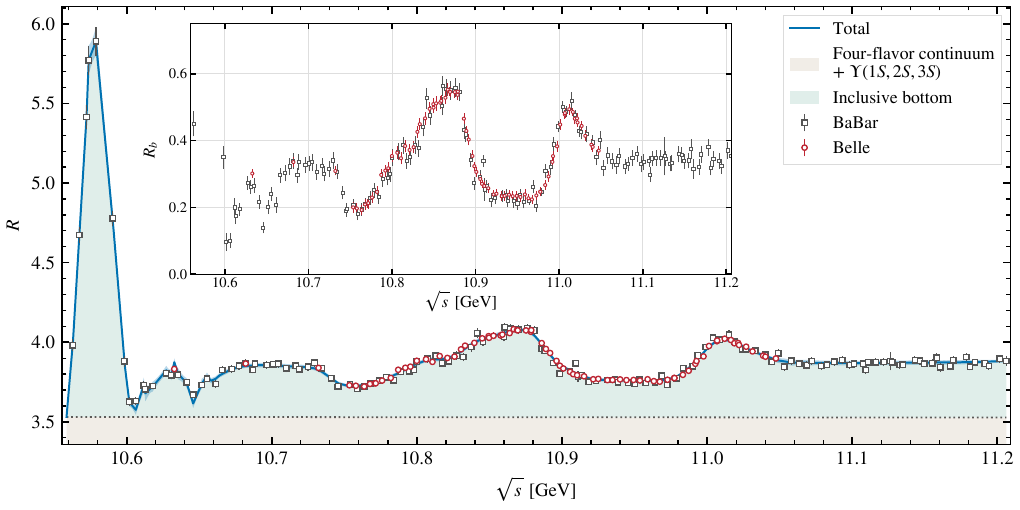}
 \caption{Total Born $R$ in the bottom region (blue curve), with its pointwise central 68\% interval. The beige shading shows the four-flavor continuum and narrow-resonance contributions. The green shading above it shows the inclusive bottom contribution. The squares (BaBar~\cite{BaBar:2008cmq}) and circles (Belle~\cite{Belle:2015aea}) give pointwise Born estimates. The inset shows the inclusive bottom ratio $R_b$. In each joint sample we determine the ISR correction from the smoothed observed spectrum and its unfolded dressed spectrum. At each scan energy, we multiply the sampled, unsmoothed value of the observed $R_b$ by the ISR and VP undressing factors from the same draw. The main panel adds the sampled four-flavor continuum and narrow-resonance contributions. The markers and error bars give the sample means and standard deviations. The BaBar input includes the narrow-return subtraction and the fixed relative normalization of 1.066 from Ref.~\cite{Dong:2020tdw}. The blue curve includes the smoothing of the combined spectrum.}
 \label{fig:bottomR}
\end{figure*}

We use the combined BaBar and Belle scan~\cite{BaBar:2008cmq,Belle:2015aea,Dong:2020tdw}, with the bottom contribution set to zero at the threshold node. Following our previous study~\cite{Dong:2020tdw}, we smooth the observed bottom cross section and unfold ISR by solving the radiator convolution on a grid where the dressed cross section is piecewise linear in $s$.  At each VP iteration we multiply the unfolded bottom cross section by the current $U(s)$ and add the four-flavor Born continuum. Thus only the measured bottom component undergoes ISR unfolding and VP removal. Appendix~\ref{app:smoothing} specifies the subsequent local smoothing of the total spectrum. Figure~\ref{fig:bottomR} shows the reconstructed Born spectrum and the individual scan measurements converted to the Born convention.

\subsection{$11.2062$ to $200\GeV$: five-flavor continuum}
Above the scan endpoint, we include $b\bar b$ production in the perturbative continuum and evaluate $R_{udscb}$ using the prescription given above for $R_{udsc}$, now with five active flavors. Across the upper end of the scan we smooth the joined spectrum with a Gaussian with standard deviation $\sigma=20\,\mathrm{MeV}$, as detailed in Appendix~\ref{app:smoothing}.

\subsection{Dispersion tail above $200\GeV$}
For $E>E_c=200\GeV$ we hold the continuum ratio fixed at its endpoint value $R_c$. The integral in Eq.~\eqref{eq:dispersion} over $t>E_c^2$ then gives the real contribution $\Pi_{\rm tail}(s)=(\alpha R_c/3\pi)\ln(1-s/E_c^2)$ throughout the tabulated range $s<E_c^2$.

\section{Results}\label{sec:vpresults}
\begin{figure*}[t]\centering
\includegraphics[width=\textwidth]{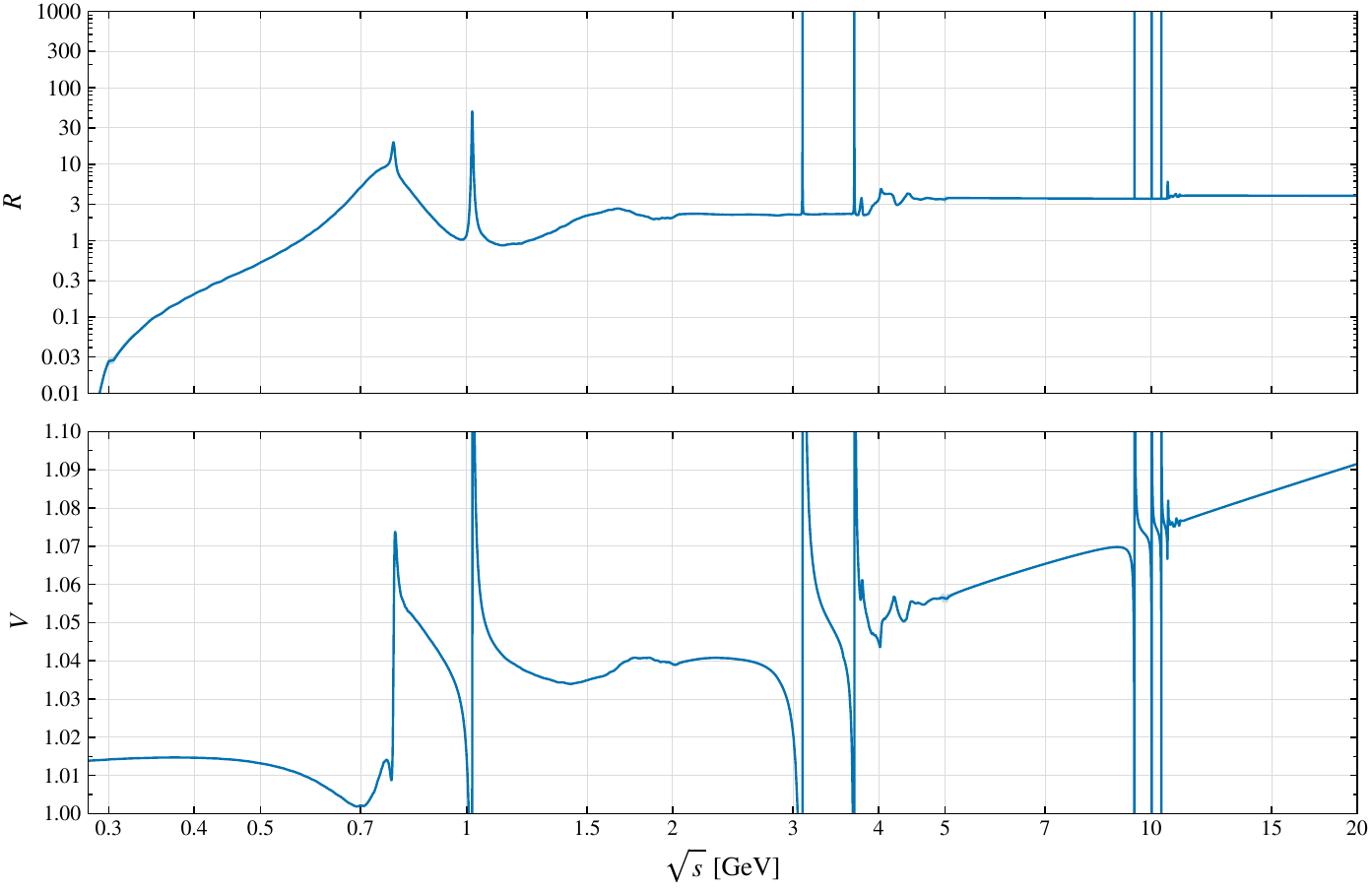}
\caption[The total Born hadronic ratio and VP factor]{Total Born hadronic ratio (upper panel) and the VP factor (lower panel). The bands give the pointwise central 68\% intervals of the propagated inputs (Appendix~\ref{app:errors}).~\globaldata}\label{fig:global}
\end{figure*}

\begin{figure*}[t]\centering
\includegraphics[width=\textwidth]{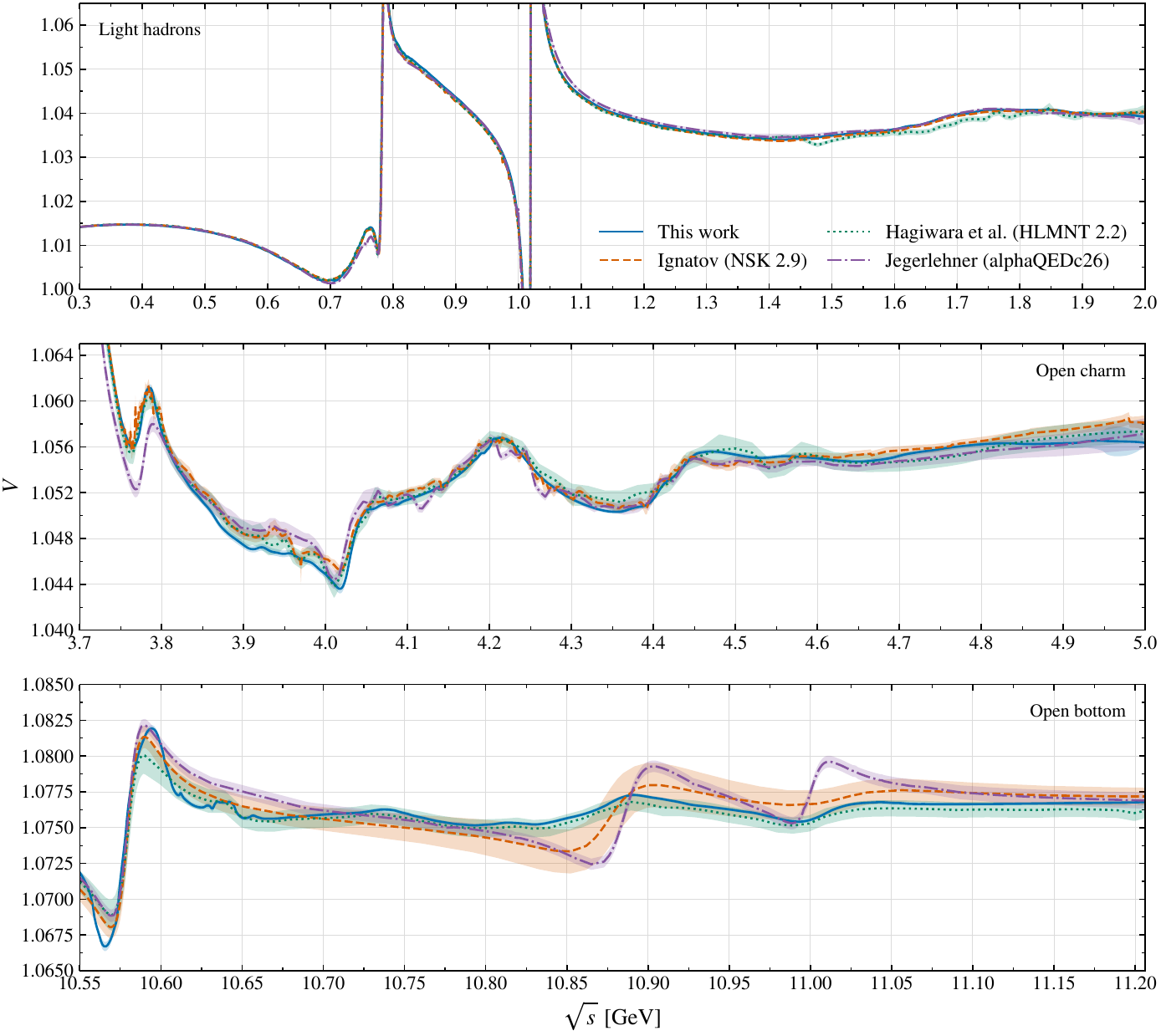}
\caption[Regional VP comparisons]{The VP factor in the light-hadron, charm and bottom regions. Our band shows the central 68\% interval. Our bottom-region uncertainty is smaller than in our 2020 analysis~\cite{Dong:2020tdw}, primarily because that analysis treated the uncertainties in $R$ as fully correlated across energies from $0.36$ to $2.0\GeV$. The HLMNT band is a linear error envelope obtained from the separate real- and imaginary-part uncertainties.~\globaldata}\label{fig:ratios}
\end{figure*}

Figure~\ref{fig:global} shows the reconstructed Born ratio $R(s)$ together with the total VP factor obtained from it. Here the total VP includes the electron, muon and tau loops and the five-flavor hadronic contribution from $u,d,s,c,b$. The uncertainty bands in Fig.~\ref{fig:global} reflect the propagated measurement and parameter uncertainties. These bands are conditional on the adopted channel coverage, the charm-region light-quark continuum and the smoothing and perturbative prescriptions. 
Figure~\ref{fig:ratios} compares $V(s)$ with the evaluations of Ignatov (NSK~2.9)~\cite{NSK}, Hagiwara et al.\ (HLMNT~2.2)~\cite{Hagiwara:2011af}, and Jegerlehner (alphaQEDc26)~\cite{alphaQED26}. The curves show similar resonance structure at low energies. The uncertainty band obtained under the nominal input choices in this work is generally narrower in the open-charm and open-bottom regions. The evaluations share some experimental inputs and use different uncertainty prescriptions.

Dimuon data could test our results for $V(s)$. With consistent radiative conventions, the ratio of the dressed one-photon dimuon cross section to its pointlike Born value measures the same factor. BESIII extracts the cross section in Fig.~3(a) of Ref.~\cite{Ablikim:2020jrn} using an ISR correction derived from a coherent fit of a Born continuum amplitude and dressed resonance amplitudes. A quantitative test would need to account for this line-shape dependence and the common normalization uncertainty of the scan~\cite{Ablikim:2020jrn,Farrar:2023zmj}.

As an application of the reconstructed Born spectrum, we evaluate $a_\mu^{\rm HVP,LO}=(\matchedAmu)\times10^{-10}$. As discussed in the 2025 Muon $g-2$ Theory Initiative White Paper~\cite{Aliberti:2025beg}, this integral is particularly sensitive to the two-pion spectrum near the $\rho$ resonance. The $a_\mu^{\rm HVP,LO}$ evaluation here uses the same CMD-3 and BaBar two-pion inputs, lower integration limit, and narrow-resonance normalization as our calculation of $V(s)$. The quoted uncertainty propagates their experimental errors together with the other input uncertainties, without an additional allowance for the difference between the two spectra. As another application, at the $Z$ pole we obtain $\Delta\alpha_{\rm had}^{(5)}(M_Z^2)=(\matchedAlpha)\times10^{-4}$, consistent with earlier dispersive evaluations~\cite{Davier:2019can,Keshavarzi:2019abf}.

To illustrate the sensitivity to the two-pion input, we keep the nominal VP correction for undressing and vary the spectrum only over $0.600<\sqrt{s}<0.8832\GeV$. The two-pion contribution from this interval to $10^{10}a_\mu^{\rm HVP,LO}$ is $\pionCombined$ for the reference combination (propagated uncertainty $\pionSigma$), $\pionCMD$ for CMD-3 alone, and $\pionBaBar$ for BaBar alone. Both shifts exceed the propagated uncertainty of the reference integral. Inserting the same replacements in the dispersion relation with the rest of the spectrum fixed shifts $V$ by approximately $\pionCMDShift$ and $\pionBaBarShift$, respectively, at both $\sqrt{s}=4.26$ and $10.865\GeV$. These variations measure the sensitivity to the choice of input in this interval.

To quantify the effect of the updated charm data, we integrate the two $R$ spectra in Fig.~\ref{fig:charmRbesii} over $3.7$--$5.0\GeV$ with the same kernels. As Table~\ref{tab:charm_moments} shows, the updated spectrum shifts both charm-region integrals by less than $0.5\%$ and reduces their propagated uncertainties by nearly a factor of four when the missing-channel prescription and the light-quark continuum $R_{uds}=2.139$ are held fixed. With all other contributions held fixed, the updated charm input raises the dispersive prediction for $a_\mu$ by $\charmAmuChange\times10^{-10}$, much smaller than the propagated uncertainty of the full integral. The main effect of the update is on the conditional uncertainty of the charm contribution.

\begin{table}[tb]
\caption{Contributions from $3.7\leq\sqrt{s}\leq5.0\GeV$. The shift is the change in central value relative to BESII. The error ratio compares the propagated uncertainties, $\sigma_{\rm BESII}/\sigma_{\rm new}$, with $R_{uds}=2.139$ and the missing-channel prescription held fixed in the reconstruction.}
\label{tab:charm_moments}
\begin{ruledtabular}
\begin{tabular*}{\columnwidth}{@{\extracolsep{\fill}}lcccc@{}}
Quantity & BESII & This work & Shift & Error ratio \\
\hline
$10^{10}a_\mu^{\rm HVP,LO}$ & $\charmBesAmu$ & $\charmNewAmu$ & $\charmShiftAmu$ & $\charmRatioAmu$ \\
$10^4\Delta\alpha_{\rm had}^{(5)}(M_Z^2)$ & $\charmBesAlpha$ & $\charmNewAlpha$ & $\charmShiftAlpha$ & $\charmRatioAlpha$ \\
\end{tabular*}
\end{ruledtabular}
\end{table}

\section{Summary}
We have compiled a global hadronic $R$ spectrum from exclusive light-hadron cross sections, inclusive measurements, charm and bottom production data, and the high-energy perturbative continuum. In the charm region, exclusive $D\bar D$ cross sections near threshold and inclusive BESIII $D$-meson measurements constrain the open-charm meson contribution. We combine it with exclusive hidden-charm and charmed-baryon cross sections and the light-quark continuum to reconstruct the continuum through $4.9509\GeV$. From there we interpolate the total Born $R$ linearly in energy to the inclusive BESII measurement at $5\GeV$. Iterating the dispersion relation yields the total Born cross section and the corresponding timelike VP factor. As a by-product, integrating the reconstructed Born spectrum gives $a_\mu^{\rm HVP,LO}=(\matchedAmu)\times10^{-10}$ and $\Delta\alpha_{\rm had}^{(5)}(M_Z^2)=(\matchedAlpha)\times10^{-4}$. The quoted uncertainties on both results propagate the adopted input covariance at fixed channel coverage, charm-region light continuum, smoothing and perturbative prescriptions. They include no additional uncertainty for the spread among two-pion measurements.

The tables prepared for the accompanying repository~\cite{github} (\globaldata) give the total hadronic Born cross section, $R$, and the timelike VP factor $V(s)$, with the limits of their pointwise central 68\% intervals. The global table covers $0.28$--$199.9\GeV$, and separate tables cover the charm and bottom regions. 

\begin{acknowledgments}
This work is supported in part by the National Natural Science Foundation of China (NSFC) under Grants No. 12361141819 and 12335004, by the Deutsche Forschungsgemeinschaft (DFG) under Grant No.~525056915 and under Germany's Excellence Strategy---EXC 3107---Project-ID 533766364, and by the CAS President's International Fellowship Initiative (PIFI) under Grant No.~2025PD0022.
\end{acknowledgments}
\appendix
\renewcommand{\thesubsection}{\thesection.\arabic{subsection}}
\makeatletter\let\p@subsection\@empty\makeatother
\input{appendix_narrow}
\input{appendix_low}
\input{appendix_charm}

\input{appendix_bottom}

\input{appendix_checks}
\makeatletter
\def\@bibstyle{apsrev4-2-jhep}
\makeatother
\bibliography{references}
\end{document}

%% file: tables/matched_observables.tex
\newcommand{\matchedDirections}{5054}
\newcommand{\matchedAmu}{705.82\pm2.77}
\newcommand{\matchedAlpha}{276.33\pm0.43}
\newcommand{\matchedIterations}{5}
\newcommand{\matchedTolerance}{6.69\times10^{-9}}
\newcommand{\nominalAmu}{705.820}
\newcommand{\alternativeAmu}{705.806}
\newcommand{\widthShiftAmu}{0.005}
\newcommand{\nominalAlpha}{276.327}
\newcommand{\alternativeAlpha}{276.308}
\newcommand{\widthShiftAlpha}{0.044}
\newcommand{\JpsiMass}{3095.788(21)}
\newcommand{\JpsiMassShift}{-1.112}
\newcommand{\JpsiWidth}{69.5(18)}
\newcommand{\JpsiWidthShift}{-23.1}
\newcommand{\JpsiElectron}{5.294(94)}
\newcommand{\JpsiElectronShift}{-0.234}
\newcommand{\PsiTwoMass}{3685.630(13)}
\newcommand{\PsiTwoMassShift}{-0.467}
\newcommand{\PsiTwoWidth}{281.9(91)}
\newcommand{\PsiTwoWidthShift}{-10.7}
\newcommand{\PsiTwoElectron}{2.222(37)}
\newcommand{\PsiTwoElectronShift}{-0.104}
\newcommand{\UpsOneMass}{9460.134(98)}
\newcommand{\UpsOneMassShift}{-0.266}
\newcommand{\UpsOneWidth}{45.3(13)}
\newcommand{\UpsOneWidthShift}{-8.8}
\newcommand{\UpsOneElectron}{1.250(17)}
\newcommand{\UpsOneElectronShift}{-0.090}
\newcommand{\UpsTwoMass}{10023.28(50)}
\newcommand{\UpsTwoMassShift}{-0.12}
\newcommand{\UpsTwoWidth}{28.0(26)}
\newcommand{\UpsTwoWidthShift}{-4.0}
\newcommand{\UpsTwoElectron}{0.570(10)}
\newcommand{\UpsTwoElectronShift}{-0.042}
\newcommand{\UpsThreeMass}{10355.01(50)}
\newcommand{\UpsThreeMassShift}{-0.09}
\newcommand{\UpsThreeWidth}{17.4(19)}
\newcommand{\UpsThreeWidthShift}{-2.9}
\newcommand{\UpsThreeElectron}{0.4122(74)}
\newcommand{\UpsThreeElectronShift}{-0.031}
\newcommand{\charmNewAmu}{7.297(63)}
\newcommand{\charmBesAmu}{7.278(242)}
\newcommand{\charmShiftAmu}{+0.26\%}
\newcommand{\charmRatioAmu}{3.83}
\newcommand{\charmNewAlpha}{15.81(14)}
\newcommand{\charmBesAlpha}{15.74(53)}
\newcommand{\charmShiftAlpha}{+0.44\%}
\newcommand{\charmRatioAlpha}{3.72}
\newcommand{\charmAmuChange}{0.019}
\newcommand{\pionCombined}{376.23}
\newcommand{\pionSigma}{1.83}
\newcommand{\pionCMD}{380.55}
\newcommand{\pionBaBar}{371.24}
\newcommand{\pionCMDShift}{+7.0\times10^{-5}}
\newcommand{\pionBaBarShift}{-8.0\times10^{-5}}
\newcommand{\phiFitMass}{1019.23}
\newcommand{\phiFitWidth}{4.20}
\newcommand{\phiFitChisq}{721}

%% file: appendix_narrow.tex
\section{Matching the narrow resonances}\label{app:narrowmatching}

\subsection{Bare line shapes and matching conditions}

We separate the five narrow states, $J/\psi$, $\psi(2S)$ and
$\Upsilon(1S,2S,3S)$, from the smooth hadronic continuum and treat their
contributions to the undressed hadronic spectral function explicitly.
Here ``bare'' or ``undressed'' refers to the removal of reducible
photon vacuum-polarization dressing. For each resonance, the physical inputs are the
PDG mass $M_i$, total width $\Gamma_i$, and electronic width
$\Gamma_{ee,i}^{\rm input}$~\cite{ParticleDataGroup:2026mpi}. The
quantities to be determined are the spectral parameters
$\hat M_i$, $\hat\Gamma_i$, and $\hat\Gamma_{ee,i}$.

We write the Born spectrum as
\begin{equation}
 R(s)=R_{\rm cont}(s)+\sum_i R_i^0(s)~,\label{eq:RBs}
\end{equation}
and parameterize each narrow-state contribution by a positive,
constant-width Breit--Wigner form,
\begin{equation}
 R_i^0(s)=
 \frac{9s\,\hat\Gamma_{ee,i}\hat\Gamma_i}
 {\alpha^2\bigl[(s-\hat M_i^2)^2+
        \hat M_i^2\hat\Gamma_i^2\bigr]}~,
 \quad s>4m_\pi^2~.
 \label{eq:matched-born}
\end{equation}
Thus $\hat M_i$ and $\hat\Gamma_i$ determine the position and width of
the undressed line shape, while $\hat\Gamma_{ee,i}$ parameterizes its
normalization. Equation~\eqref{eq:matched-born} constitutes the main
model assumption in the narrow-state treatment: the resonance
contributions are taken to be additive, positive, and incoherent with
the smooth continuum at the level of the undressed inclusive spectrum.

Only the inclusive spectral function enters the dispersion relation.
Consequently, an additional constant hadronic branching factor
multiplying $R_i^0$ would be exactly degenerate with the normalization
parameter $\hat\Gamma_{ee,i}$ and can be absorbed into it. Such a factor
therefore has no independent effect on the fitted inclusive
$R_i^0$, on the resulting vacuum polarization, or on the pole matching.
Separating a hadronic branching fraction from the spectral normalization,
or assigning the resonance strength to individual exclusive final
states, would require additional decay information. Likewise, possible
interference phases in common exclusive channels are not determined by
the pole constraints and are not included in the present spectral
decomposition.

Once the undressed spectrum is specified, its contribution to the
physical-sheet vacuum polarization follows from the once-subtracted
dispersion relation,
\begin{equation}
 \Pi_i^{\rm I}(z)=
 -\frac{\alpha z}{3\pi}
 \int_{4m_\pi^2}^{\infty}
 \frac{R_i^0(t)}{t(t-z)}\,dt~,
 \label{eq:matched-pi}
\end{equation}
where $z$ is the complex squared energy and $z=s+i0$ denotes the
physical upper rim. The relation between the spectral function and
$\Pi_i$ in Eq.~\eqref{eq:matched-pi} does not rely on treating the
vacuum polarization as a small perturbation.

The physical resonance parameters are imposed through the poles and
electromagnetic residues of the fully dressed photon propagator. We
interpret the input masses and total widths as constant-width
Breit--Wigner parameters of the physical resonances and use
\begin{equation}
 z_i=M_i^2-iM_i\Gamma_i
 \label{eq:matched-target-poles}
\end{equation}
as the target poles. On the physical sheet, the scalar part of the full
transverse photon propagator is
\begin{equation}
 D_{\gamma\gamma}^{\rm I}(z)
 =
 \frac{1}{z[1-\Pi^{\rm I}(z)]}~,
 \label{eq:physical-photon-propagator}
\end{equation}
with
\begin{equation}
 \Pi^{\rm I}(z)
 =
 \Pi_{\rm lep}^{\rm I}(z)
 +\Pi_{\rm cont}^{\rm I}(z)
 +\sum_j\Pi_j^{\rm I}(z)~.
\end{equation}
Equation~\eqref{eq:physical-photon-propagator} is the solution of the
Dyson equation for the full photon propagator. It may formally be
expanded as a geometric series in $\Pi$ only where that series
converges. Our calculation does not use this expansion. In particular,
near an ultranarrow resonance the magnitude of the resonance
contribution to $\Pi$ need not be smaller than unity and the full inverse
propagator $z[1-\Pi(z)]$ is evaluated directly.

The resonance poles lie on the appropriate unphysical sheets. For the
$i$th state we analytically continue through the cuts of the channels
open at $M_i$. On the resulting sheet, denoted by $\mathrm{II}$, we
write
\begin{align}
 D_{\gamma\gamma}^{\rm II}(z)&=\frac{1}{zF(z)}~,\\
 F(z)&=
 1-\Pi_{\rm lep}^{\rm II}(z)
  -\Pi_{\rm cont}^{\rm II}(z)
  -\sum_j\Pi_j^{\rm II}(z)~.
 \label{eq:matched-propagator}
\end{align}
The continuation of each hadronic contribution follows from its
discontinuity,
\begin{equation}
 \Pi^{\rm II}(z)
 =
 \Pi^{\rm I}(z)
 -\frac{2i\alpha}{3}R^{\rm ana}(z)~,
\end{equation}
where $R^{\rm ana}(z)$ denotes the corresponding local analytic
continuation of the real-axis spectral function.

At a simple zero $z_i$ of $F$, the pole residue of the full photon
propagator is
\begin{equation}
 \mathop{\rm Res}_{z=z_i}D_{\gamma\gamma}^{\rm II}(z)
 =
 \frac{1}{z_iF'(z_i)}~.
\end{equation}
With Born electron vertices attached, this residue defines the
electronic coupling width
\begin{equation}
 \Gamma_{ee,i}^{\rm c}
 =
 \frac{\alpha M_i}{3}
 \left|
 \mathop{\rm Res}_{z=z_i}
 D_{\gamma\gamma}^{\rm II}(z)
 \right|
 =
 \frac{\alpha M_i}{3}
 \left|
 \frac{1}{z_iF'(z_i)}
 \right|
 \label{eq:matched-pole-residue}
\end{equation}
in the narrow-resonance and massless-electron approximation
~\cite{Anashin:2011ku}. 

The electronic width entering the pole-residue matching requires a
definite convention for finite QED corrections at the decay vertex.
The widths quoted by the PDG are physical quantities extracted from
experimental measurements, but for the five narrow resonances
considered here the tabulated values do not specify a uniform treatment
of the finite radiative contribution from $e^+e^-(\gamma)$. They
therefore need not coincide exactly with the coupling width in
Eq.~\eqref{eq:matched-pole-residue}, where the external electron vertex
is taken at Born level. We parameterize this possible convention
difference by
\begin{equation}
 \Gamma_{ee,i}^{\rm input}
 =
 C_{ee,i}^{\rm FSR}\,
 \Gamma_{ee,i}^{\rm c}~.
 \label{eq:fsr-convention}
\end{equation}
This finite decay-vertex correction is distinct from the vacuum
polarization already contained in the dressed photon propagator.

The matching conditions are therefore
\begin{equation}
 \begin{aligned}
 F(z_i)&=0~,\\
 \frac{\Gamma_{ee,i}^{\rm input}}
      {C_{ee,i}^{\rm FSR}}
 &=
 \frac{\alpha M_i}{3}
 \left|
 \frac{1}{z_iF'(z_i)}
 \right|~.
 \end{aligned}
 \label{eq:matched-conditions}
\end{equation}
For each state the complex pole condition supplies two real constraints
and the electronic normalization supplies the third. For a fixed
continuum, the five resonances therefore provide fifteen real equations
for the fifteen parameters
$\{\hat M_i,\hat\Gamma_i,\hat\Gamma_{ee,i}\}$. They are solved
simultaneously, so that the background at each pole contains the
leptonic VP, the current hadronic continuum, and the other four
narrow-state contributions.

Our nominal choice is
$C_{ee,i}^{\rm FSR}=1$, corresponding to identifying the quoted
electronic width with the Born-vertex pole normalization. This is an
adopted matching convention. The PDG $\Upsilon$ compilation includes
QED effects in the electronic decay~\cite{PDGUpsilonWidths}, while the
tabulated widths alone do not establish a common subtraction of finite
electronic FSR for all five states. For a photon-inclusive electronic
width, the leading massless conversion is~\cite{Keshavarzi:2018mgv}
\begin{equation}
 C_{ee,i}^{\rm FSR}
 =
 1+\frac{3\alpha}{4\pi}.
\end{equation}
We therefore repeat the complete pole
matching with this alternative convention to quantify the associated
numerical sensitivity.

Table~\ref{tab:narrowparams} compares the physical resonance inputs with
the matched undressed spectral parameters.
\input{tables/narrow_parameters}

\subsection{Analytic continuation to the resonance poles}
The integral in Eq.~\eqref{eq:matched-pi} has the closed form
\begin{align}
 \Pi_i^{\rm I}(z)
 &=-\frac{3\hat\Gamma_{ee,i}z}
          {2\pi i\alpha\hat M_i}
   \bigl[
   J(\hat M_i^2+i\hat M_i\hat\Gamma_i,z)\notag\\
 &\hspace{5em}
   -J(\hat M_i^2-i\hat M_i\hat\Gamma_i,z)
   \bigr]~,\notag\\
 J(y,z)
 &=\frac{\log[1-z/(4m_\pi^2)]-\log[1-y/(4m_\pi^2)]}
         {y-z}~.
 \label{eq:narrow-kernel}
\end{align}
The logarithms take their principal values on sheet~I. The removable
limit is $J(y,y)=1/(4m_\pi^2-y)$, evaluated on the same local branch.
Just below an open hadronic cut, the continuation is
\begin{equation}
 \Pi_i^{\rm II}(z)=\Pi_i^{\rm I}(z)
                  -\frac{2i\alpha}{3}R_i^0(z)~,
 \label{eq:narrow-continuation}
\end{equation}
where $R_i^0(z)$ denotes the rational function in
Eq.~\eqref{eq:matched-born}, continued without the real-axis threshold
restriction. The sign follows from
$\operatorname{Im}\Pi_i(s+i0)=-\alpha R_i^0(s)/3$.

For the continuum contribution on sheet~I, only the real-axis spectrum is required,
\begin{equation}
 \Pi_{\rm cont}^{\rm I}(z)=
 -\frac{\alpha z}{3\pi}
 \int_{4m_\pi^2}^{\infty}
 \frac{R_{\rm cont}(t)}{t(t-z)}\,dt~.
\end{equation}
The integral therefore defines $\Pi_{\rm cont}^{\rm I}(z)$ for complex $z$
without requiring a global analytic continuation of the data-driven
continuum spectrum.
To continue $\Pi_{\rm cont}$ through the cut near a resonance pole, however,
we also need a local analytic continuation of its discontinuity. In our
implementation the continuum Born cross section is interpolated piecewise
linearly in $s$. On the interpolation segment containing $M_i^2$ we write
\begin{equation}
 \sigma_{\rm cont}^0(s)=p_i+q_i s~.
\end{equation}
By definition, we then have \begin{equation}
 R_{\rm cont}^{\rm ana}(z)=\frac{3z}{4\pi\alpha^2}(p_i+q_i z)~.
 \label{eq:continuum-local}
\end{equation}
We define the
local analytic continuation of this interpolation segment by replacing
$s$ with the complex variable $z$. 
This continuation is needed only in a neighborhood of the resonance pole.
Using
\begin{align}
 \operatorname{Disc}\Pi_{\rm cont}(s)
 &\equiv
 \Pi_{\rm cont}(s+i0)-\Pi_{\rm cont}(s-i0)\notag\\
 &=
 -\frac{2i\alpha}{3}R_{\rm cont}(s)~,
\end{align}
the continuation through the continuum cut on the sheet relevant to the
$i$th resonance is therefore
\begin{align}
 \Pi_{\rm cont}^{\rm II}(z)
 &=
 \Pi_{\rm cont}^{\rm I}(z)
 -\frac{2i\alpha}{3}R_{\rm cont}^{\rm ana}(z)
 \notag\\&=
 \Pi_{\rm cont}^{\rm I}(z)
 -\frac{iz}{2\pi\alpha}(p_i+q_i z)~.
 \label{eq:continuum-continuation}
\end{align}
The pole lies well within a single interpolation segment for each of the
five narrow states, so this local continuation does not cross a continuum
interpolation node.

The constant-$R$ tail starting at $\sqrt{s}=200\GeV$ contributes an
analytic function near all five poles. For each lepton, we continue the
one- and two-loop functions from the upper rim, crossing its cut only
if $M_i>2m_\ell$. In the representation used here, with
$v_\ell(z)=\sqrt{1-4m_\ell^2/z}$, the open-channel logarithm of
$(v_\ell-1)/(v_\ell+1)$ is continued as
$\log[(1-v_\ell)/(1+v_\ell)]+i\pi$ near the pole. All functions are
continued along the same path and closed channels retain their
physical-sheet branches. 

\subsection{Continuum fit and matched parameters}
At each VP iteration we determine the continuum in the $2$--$3.7\GeV$ region from a correlated fit to 35 published Born measurements from KEDR and BESIII. The 21 KEDR scan energies serve as interpolation nodes for the light-quark continuum. The low-energy spectrum fixes $R_{uds}$ at $1.937\GeV$, and we set $R_{uds}=2.139$ at $3.7194\GeV$. The values of $R_{uds}$ at the remaining 19 nodes are free parameters of the fit. For each trial continuum we solve Eq.~\eqref{eq:matched-conditions} for all five resonances. The 14 inclusive BESIII points and the 12 inclusive KEDR points constrain $R(s)$ in Eq.~\eqref{eq:RBs}, 
while the nine KEDR points reported as $R_{uds}$ constrain the light-quark continuum directly. The $J/\psi$ and $\psi(2S)$ dominate the narrow-state contribution in this region. The three $\Upsilon$ states enter through their distant tails, and their poles probe the continuum at the corresponding bottomonium energies. The continuum outside the fitted region is supplied by the global reconstruction at the current VP. The published Born data stay fixed while the fitted continuum and all five matched line shapes enter the next VP update.

After \matchedIterations{} VP iterations, the maximum relative change in $U$ at the
energies for which the input spectrum depends on the VP is
$\matchedTolerance$. The matched parameters are given in Table~\ref{tab:narrowparams}.
An independent check of the dressed propagator reproduces all five input
pole positions and electronic widths to within their numerical matching tolerances.

Repeating the pole matching and continuum fit with
$C_{ee,i}^{\rm FSR}=1+3\alpha/(4\pi)$ changes
$10^{10}a_\mu^{\rm HVP,LO}$ from $\nominalAmu$ to $\alternativeAmu$ and
$10^4\Delta\alpha_{\rm had}^{(5)}(M_Z^2)$ from $\nominalAlpha$ to $\alternativeAlpha$. These shifts amount to $\widthShiftAmu{}\sigma$ and $\widthShiftAlpha{}\sigma$, respectively. These shifts provide a separate check of the electronic-width convention.

%% file: tables/narrow_parameters.tex
\begin{table*}[t]\centering\small\setlength{\tabcolsep}{3pt}
\caption{Physical resonance parameters from the PDG~\cite{ParticleDataGroup:2026mpi} and the corresponding bare parameters obtained by pole matching with $C_{ee,i}^{\rm FSR}=1$. Each $\Delta$ gives the bare central value minus the corresponding PDG central value. The PDG input uncertainties are symmetrized.}\label{tab:narrowparams}
\begin{tabular*}{\textwidth}{@{\extracolsep{\fill}}lrrrrrrrrr@{}}\toprule
 & \multicolumn{3}{c}{Mass [MeV]} & \multicolumn{3}{c}{Total width [keV]} & \multicolumn{3}{c}{Electronic width [keV]} \\
\cmidrule(lr){2-4}\cmidrule(lr){5-7}\cmidrule(lr){8-10}
State & PDG & Bare & $\Delta M$ & PDG & Bare & $\Delta\Gamma$ & PDG & Bare & $\Delta\Gamma_{ee}$ \\ \midrule
$J/\psi$ & $3096.9004(62)$ & $\JpsiMass$ & $\JpsiMassShift$ & $92.6(17)$ & $\JpsiWidth$ & $\JpsiWidthShift$ & $5.528(99)$ & $\JpsiElectron$ & $\JpsiElectronShift$ \\
$\psi(2S)$ & $3686.097(11)$ & $\PsiTwoMass$ & $\PsiTwoMassShift$ & $292.6(91)$ & $\PsiTwoWidth$ & $\PsiTwoWidthShift$ & $2.327(39)$ & $\PsiTwoElectron$ & $\PsiTwoElectronShift$ \\
$\Upsilon(1S)$ & $9460.400(98)$ & $\UpsOneMass$ & $\UpsOneMassShift$ & $54.0(13)$ & $\UpsOneWidth$ & $\UpsOneWidthShift$ & $1.340(18)$ & $\UpsOneElectron$ & $\UpsOneElectronShift$ \\
$\Upsilon(2S)$ & $10023.40(50)$ & $\UpsTwoMass$ & $\UpsTwoMassShift$ & $32.0(26)$ & $\UpsTwoWidth$ & $\UpsTwoWidthShift$ & $0.612(11)$ & $\UpsTwoElectron$ & $\UpsTwoElectronShift$ \\
$\Upsilon(3S)$ & $10355.10(50)$ & $\UpsThreeMass$ & $\UpsThreeMassShift$ & $20.3(19)$ & $\UpsThreeWidth$ & $\UpsThreeWidthShift$ & $0.443(8)$ & $\UpsThreeElectron$ & $\UpsThreeElectronShift$ \\
\bottomrule\end{tabular*}
\end{table*}

%% file: appendix_low.tex
\section{Low-energy exclusive measurements}\label{app:low}
\begingroup
The low-energy compilation contains 3481 cross-section inputs for 40 exclusive channels, including 3100 dressed and 336 fixed Born measurements for the channel reconstruction. Another 45 fixed Born $K^+K^-$ bins from BaBar enter the local $\phi$ fit. Table~\ref{tab:lowinputs} lists the 122 datasets that contribute central values. Measurements reported only as upper limits are excluded from the fit.

For $\pi^0\gamma$, we combine the new SND scan~\cite{SND:2026obp} with the earlier independent sample~\cite{Achasov:2018ujw}. We use the 23 measured values below $2\GeV$, including the two negative central values. SND normalizes the luminosity to $\gamma\gamma$ and unfolds ISR. On this basis we treat the reported cross sections as dressed and apply our VP correction. We take the statistical errors as independent and the quoted systematic errors as fully correlated within the new sample.

\input{tables/low_inputs}

\subsection{Combination of measurements and energy coverage}
For a given final state, each experimental cross-section series constitutes one dataset. We use published covariance matrices or reconstruct them from the reported error sources. When only separate statistical and systematic errors are given, we take the statistical errors to be independent and the systematic errors to be fully correlated across energies within that dataset. Across channels we propagate explicitly shared inputs, including the branching fractions used in the channel weights. For separate experimental datasets we set unreported cross-channel covariances to zero, including those that could arise from a common luminosity calibration or a branching fraction used in the experimental reconstruction. If a dataset contains several measurements at exactly the same energy, we first combine those measurements with the best linear unbiased estimator (BLUE)~\cite{Lyons:1988rp}, using their covariance matrix. Linear interpolation in $E$ then gives the cross section within the assigned energy range of each dataset. At each energy node covered by two or more datasets, we use BLUE to combine their estimates of the same cross section. A measured point in one scan may thus be combined with an interpolated value from another. If $C$ is the covariance of the input measurements and $B$ maps them to the estimates at that node, the covariance used for this second BLUE combination is $BCB^{T}$. A dataset that alone covers the node supplies its value directly. Correlations between energy nodes are retained when propagating uncertainties to the channel sum. 
The two SND (2000) entries for $K_SK_L$ refer to the same scan reconstructed through $K_S\to\pi^+\pi^-$ and $K_S\to\pi^0\pi^0$, respectively~\cite{Achasov:2000am}. The initial and detailed BaBar two-pion publications describe the same sample~\cite{BaBar:2009wpw,BaBar:2012bdw}. We use it once and retain its covariance across $1.2\GeV$, where the composition of the two-pion inputs changes. For the SND three-pion data, measurements reproduced in a later table are likewise counted only once.

When summing the exclusive channels, we account for decays of intermediate resonances that also enter measured final states and use symmetry relations to estimate selected unmeasured charge modes. Section~\ref{app:bookkeeping} gives the prescriptions for the individual channels. Branching fractions common to several channels induce correlations in the sum. Unsupported contributions are omitted.

\subsection{Channel sum and shared branching fractions}\label{app:bookkeeping}
The measurements in Table~\ref{tab:lowinputs} include both intermediate resonances and their hadronic decay products. Adding all the tabulated cross sections with unit weight would therefore count some final states twice. Let $f_i(E)$ denote the combined Born cross section for channel $i$, and let $I_i(E)$ equal one within its adopted energy coverage and zero elsewhere. The selected channels give the sum
\begin{equation}
 \sigma^0_{\rm low}(E)=\sum_{i=1}^{40}I_i(E)\,a_i(E)f_i(E)+K(E)~,
\end{equation}
with the two-pion threshold contribution specified in Sec.~\ref{sec:pipithreshold}. The dimensionless weight $a_i$ specifies how much of channel $i$ enters the direct sum and equals one for most channels. The separate term $K(E)$ is the joint contribution inferred from the $K^+K^-\pi^+\pi^-\pi^0$, $K^+K^-3\pi^0$, and $K^+K^-\eta$ measurements (channels 30, 38, and 39), including the partner modes specified below. Both three-pion measurements contain decays of the same $\eta$ parent. We therefore determine their contributions together and set $a_{30}=a_{38}=a_{39}=0$ in the direct sum.

The measured parent cross sections and decay branching fractions determine the overlap corrections. For $\omega\eta$ (channel 9), the decays $\omega\to\pi^+\pi^-\pi^0$ and $\omega\to\pi^+\pi^-$ feed the measured $\eta\pi^+\pi^-\pi^0$ and $\eta\pi^+\pi^-$ final states (channels 8 and 13), respectively~\cite{BaBar:2021gyu,BaBar:2018erh,Gribanov:2019qgw}. We subtract the corresponding fractions from the parent wherever the daughter channel is included. This procedure leaves interference within the measured final-state cross sections intact.

An intermediate channel may start above the first measured energy of its decay products. The quantity $D_i=I_i+(1-I_i)(1-a_i)$ gives the fraction of channel $i$ represented in the sum. This fraction is one when the channel is included. Below its coverage, only the measured daughter fraction $1-a_i$ counts. For example, when both $\omega$ and $\eta$ decay to $\pi^+\pi^-\pi^0$, $\omega\eta$ feeds the measured six-pion channel 15 before channel 8 starts, and $\omega\eta\pi^0$ feeds the seven-pion channel 40 before channel 18 starts~\cite{BaBar:2006vzy,BaBar:2021rki}. For $\phi\eta$ (channel 32), the decays $\phi\to\pi^+\pi^-$ and $\phi\to\omega\pi^0$ feed channels 13 and 6, respectively. We use the separate PDG fit entries for $\phi\to\rho\pi+\text{direct }3\pi$ and $\phi\to\omega\pi^0$. The weights are
\begin{align}
 a_6&=1-B^\omega_{3\pi}D_{18}-B^\omega_{2\pi}D_8,\\
 a_8&=1-B^\eta_cI_{15}-B^\eta_nI_{35},\\
 a_9&=1-B^\omega_{3\pi}D_8-B^\omega_{2\pi}D_{13},\\
 a_{13}&=1-B^\eta_cI_{11}-B^\eta_nI_{12},\\
 a_{18}&=1-B^\eta_cI_{40},\\
 a_{32}&=1-B^\phi_{K^+K^-}I_{39}-B^\phi_{K_SK_L}I_{31}\notag\\
       &\quad-B^\phi_{3\pi}D_8-B^\phi_{2\pi}D_{13}-B^\phi_{\omega\pi^0}D_6,
\end{align}
where the energy arguments are suppressed. Here $B^h_X=\mathcal B(h\to X)$, $B^\eta_c=\mathcal B(\eta\to\pi^+\pi^-\pi^0)$, and $B^\eta_n=\mathcal B(\eta\to3\pi^0)$, as listed in Table~\ref{tab:br} using PDG values~\cite{ParticleDataGroup:2026mpi}.
Each measured six-pion channel enters with unit weight ($a_{15}=a_{16}=a_{35}=1$) within its adopted energy coverage.

\input{tables/low_parameters.tex}

Two further weights account for unmeasured charge modes. For channel 14, BaBar reconstructed $\omega\to\pi^+\pi^-\pi^0$ and divided the yield by the three-pion branching fraction when extracting the $\omega\pi^+\pi^-$ production cross section~\cite{BaBar:2007qju}. Thus $f_{14}$ is normalized to the parent process. We retain the $\omega\to\pi^0\gamma$ contribution and assume that the $\omega\pi^0\pi^0$ rate is half the $\omega\pi^+\pi^-$ rate. Its weight is therefore 
\begin{align}
      a_{14}=\tfrac32 B^\omega_{\pi^0\gamma}.
\end{align}
For channels 22, 27, 36, and 37, we assign the same cross section to the unmeasured $K_L$ mode as to the measured $K_S$ mode. For channel 24, the corresponding pair is $K_LK_L$ and $K_SK_S$. Including both modes gives the neutral-kaon completion factor 
\begin{align}
 a_i=2,\quad i\in\{22,24,27,36,37\}.
\end{align}

For $K^+K^-\pi^0$ (channel 21), BaBar measures the inclusive final state, while SND reports separate $\phi$ and non-$\phi$ contributions. Where both SND contributions are measured, their sum gives an estimate of the inclusive cross section that can be combined with BaBar. Where only one SND contribution is available, we use the inclusive BaBar measurement if it covers that energy. Otherwise we include only the measured SND contribution, without estimating the missing part.

To determine $K(E)$, we use common $50\,\mathrm{MeV}$ bins from $1.5$ to $2\GeV$. Let $\sigma_{\eta}$ denote the $K^+K^-\eta$ cross section, and let $\sigma_{c}$ and $\sigma_{n}$ denote the non-$\eta$ contributions to $K^+K^-\pi^+\pi^-\pi^0$ and $K^+K^-3\pi^0$, respectively. In each of the eight bins with all three measurements, their expected cross sections are
\begin{align*}
 y_{30}&=\sigma_{c}+B^\eta_c \sigma_{\eta}, &
 y_{38}&=\sigma_{n}+B^\eta_n \sigma_{\eta}, &
 y_{39}&=\sigma_{\eta} .
\end{align*}
We average the two channel-30 inputs in each bin with equal weights, then fit $\sigma_{c},\sigma_{n},\sigma_{\eta}\geq0$ using the covariance of the three measurements. This separates the two $\eta$ decay contributions so that the parent $\sigma_{\eta}$ enters the sum only once. We estimate the neutral-kaon partner of $\sigma_{c}$ to have the same rate as $\sigma_{c}$. Assuming $\omega$ dominance for this contribution, we also include the radiative decay $\omega\to\pi^0\gamma$ relative to $\omega\to3\pi$. The result in a complete bin is
\begin{equation}
 K=2(1+t_\omega)\sigma_{c}+\sigma_{n}+\sigma_{\eta},\quad
 t_\omega=\frac{B^\omega_{\pi^0\gamma}}{B^\omega_{3\pi}}.
\end{equation}
In the two lowest bins, centered at $1.525$ and $1.575\GeV$, only channels 38 and 39 are measured. There we fit $\sigma_{n}$ and $\sigma_{\eta}$ and use $K=\sigma_{n}+\sigma_{\eta}$. Between bin centers, interpolation gives $K(E)$. Within each outer half-bin the nearest bin value applies. For each complete bin we assign an independent uncertainty of $\tfrac12(1+t_\omega)\sigma_{c}$ to the neutral-partner estimate. We propagate the measurement and branching-fraction uncertainties with the fit constraints that are active at the central values.

\subsection{Uncertainty from final-state radiation}\label{app:fsr}
For measurements that include FSR as published, and for form-factor inputs in which FSR has been restored, we apply no further FSR correction. For charged multihadron measurements whose FSR convention is unclear, we retain the published central values and assign an additional $1\%$ relative uncertainty, fully correlated across energies within each dataset. We adopt the scale used by KNT18~\cite{Keshavarzi:2018mgv} as a model for the uncertainty in matching these inputs to an FSR-inclusive spectrum.

The model applies to 62 datasets of unresolved charged multihadron measurements (1706 Gaussian points). Let $\boldsymbol y=(\sigma_1,\ldots,\sigma_N)^T$ be the vector of retained Gaussian cross-section observations in their published VP conventions. Their covariance matrix $C$ has entries $C_{ij}=\operatorname{Cov}(\sigma_i,\sigma_j)$.  Here, $C_{\rm exp}$ contains the adopted experimental statistical and systematic uncertainties, while $C_{\rm input}$ also includes the additional residual FSR model uncertainty. For each affected dataset $g$, define the uncertainty vector $f_g$ by $f_{g,i}=0.01\sigma_i$ on its selected points and zero elsewhere. The term $f_gf_g^T$ represents a fully correlated uncertainty within dataset $g$. We use
\begin{align}
C_{\rm input}=C_{\rm exp}+\sum_g f_gf_g^T.
\end{align}
Experimental uncertainties attributed to FSR, including those quoted jointly with other radiative corrections, enter $C_{\rm exp}$ as published. The sum $\sum_g f_gf_g^T$ contains only our additional $1\%$ uncertainty for datasets whose treatment of final-state photons is unclear. We treat this model uncertainty as fully correlated across energies within each affected dataset and independent between datasets. Its overlap with the published radiative uncertainties is unknown, and we assume zero covariance between the two. Unknown parent--subprocess model correlations are set to zero and correlations induced by the explicit shared-input subtraction and summation maps are still propagated.

For production channels containing only neutral particles, such as $e^+e^-\to\omega\pi^0$, the leading soft-photon radiation from final-state charges is absent. Photons emitted by charged decay products belong to the decay and are treated according to the experimental reconstruction. For these neutral channels, we retain the published uncertainties.

For two-body final states, we follow the FSR treatment documented for each measurement. Where the convention is unclear, we retain the published uncertainties. Any residual FSR uncertainty in these measurements remains unquantified.

The VP calculation propagates $C_{\rm input}$ for all 3481 low-energy cross-section inputs. The resulting VP uncertainty therefore includes both the experimental uncertainties and the residual FSR uncertainty assigned to the affected datasets.

\subsection{Two-pion threshold completion}\label{sec:pipithreshold}
The lowest retained BaBar two-pion bin covers $0.300$--$0.310\GeV$~\cite{BaBar:2012bdw}. We hold its fixed Born cross section at the measured bin value from the center to the lower edge, $E_m=0.300\GeV$. Between $2m_\pi$ and $E_m$ we supply the threshold shape using the values of $|F_\pi|^2$ in Table~III of Ref.~\cite{Ananthanarayan:2018nyx}. Their determination uses analyticity, unitarity, elastic $\pi\pi$ phase information, and spacelike and timelike experimental inputs. The published table combines $e^+e^-$ and $\tau$ inputs but it does not incorporate CMD-3. The tabulated values enter directly.

Let $h(E)=|F_\pi(E^2)|^2$. The nodes at $0.297$ and $0.314\GeV$ bracket the matching energy. We interpolate $h$, rather than $F_\pi$ or the cross section, using a shape-preserving piecewise cubic Hermite interpolating polynomial (PCHIP) in $E$~\cite{FritschButland1984}. Between $2m_\pi=0.279140\GeV$ and the first table node, we continue its tangent over the remaining $1.86$ MeV. The interpolated function is positive and monotonic in the completion interval. The corresponding threshold cross section is
\begin{equation}
 g(E)=\frac{\pi\alpha(0)^2}{3E^2}
 \left(1-\frac{4m_\pi^2}{E^2}\right)^{3/2}h(E)~,
 \label{eq:pipimodel}
\end{equation}
converted from $\mathrm{GeV}^{-2}$ to nb. The function $g(E)$ carries no separate FSR factor. The BaBar measurement used for the endpoint includes FSR.

At the matching energy $E_m$, the form-factor prediction $g(E_m)$ and the reconstructed Born cross section $y_m=\sigma^0_{\pi\pi}(E_m)$ can differ. We therefore vary the normalization of $g(E)$ smoothly from unity at threshold to $y_m/g(E_m)$ at $E_m$. With $u_\pi=({E-2m_\pi})/({E_m-2m_\pi})$ the fractional distance from threshold to $E_m$, our prescription is
\begin{align}
 \sigma_{\pi\pi}^{\rm fill}(E)=g(E)\left[1+b(u_\pi)\left(\frac{y_m}{g(E_m)}-1\right)\right]~,
 \label{eq:pipimatch}
\end{align}
with $b(u_\pi)=u_\pi^2(3-2u_\pi)$.
This matching precedes the smoothing of the total spectrum described in Appendix~\ref{app:smoothing}. The BaBar endpoint is fixed during VP iteration, and its experimental uncertainty propagates with coefficient $g(E)b(u_\pi)/g(E_m)$. 

Reference~\cite{Ananthanarayan:2018nyx} gives an uncertainty $\delta h_i$ for each tabulated value $h_i$ of the squared pion form factor, but no covariance matrix across energies. Following the authors, we treat these uncertainties as fully correlated: a single parameter $\theta_\pi$ with a standard normal distribution shifts every entry to $h_i+\theta_\pi\,\delta h_i$. For each shift, we interpolate the table again and match the curve to the same experimental endpoint $y_m$. The derivative of this curve with respect to $\theta_\pi$ at $\theta_\pi=0$ gives the propagated shape uncertainty to first order. Since every shifted curve passes through $y_m$, the shape uncertainty vanishes at $E_m$. The uncertainty at the endpoint comes from the measurement of $y_m$ and is propagated separately.
In the absence of published correlations between the form-factor table and our experimental inputs, we set their cross-covariances to zero. The quoted uncertainty is conditional on our choices of interpolation, tangent extrapolation below the first node, matching energy, and radiative treatment.

\subsection{Joint Breit--Wigner reconstruction near the $\phi$}\label{sec:phiinput}
The width of the $\phi$ peak is only a few MeV. A cross section averaged over a bin on its flank can therefore differ appreciably from the value at the bin center. To resolve the peak in the dispersion input, we fit the $K^+K^-$, $K_SK_L$, and $\pi^+\pi^-\pi^0$ measurements together over $0.995$--$1.060\GeV$. For measurements reported as bin averages, we average the predicted cross section over the energy interval quoted by the experiment. The same $\phi$ resonance appears in all three channels~\cite{Achasov:2000am}. The channels therefore share a mass $m$ and width $\Gamma_0=\Gamma(m)$, with separate strengths and backgrounds. For channel $c$ we write the Born cross section as
\begin{equation}
 \begin{aligned} f_c^{\rm fit}(E)&=P_c(E)\Bigl|A_c\frac{m\Gamma_0}{m^2-E^2-iE\Gamma(E)}\\ &\qquad\qquad{}+ b_c+d_c\frac{E-E_*}{\Lambda}\Bigr|^2~. \end{aligned}
 \label{eq:phibw}
\end{equation}
The first term in the amplitude describes the resonance with real strength $A_c$. The complex constant $b_c$ and real slope $d_c$ describe a slowly varying background that can interfere with the resonance. We fix the reference energy $E_*=1.0193\GeV$ and the scale $\Lambda=0.020\GeV$. The fit has 14 real parameters: $m$ and $\Gamma_0$, plus four per channel ($A_c$, the real and imaginary parts of $b_c$, and $d_c$).

The two kaon thresholds lie close to the $\phi$. We include their $P$-wave threshold dependence both in the final-state factor $P_c(E)$ and in the corresponding partial widths.
For $c=+,0$, let $m_{K_c}$ denote the corresponding kaon mass. Then
\begin{equation}
 \begin{aligned}
 P_c(E)&=\frac{\beta_c(E)^3}{\beta_c(m)^3}\frac{m^2}{E^2}, \\
 \beta_c(E)&=\sqrt{\max\left(1-4m_{K_c}^2/E^2,0\right)}.
 \end{aligned}
\end{equation}
The energy-dependent width is
\begin{equation}
 \Gamma(E)=\Gamma_0\left[1-B_+-B_0+
 \frac{E}{m}\sum_{c=+,0} B_c
 \left(\frac{\beta_c(E)}{\beta_c(m)}\right)^3\right].
\end{equation}
The charged and neutral kaon branching fractions $B_+\equiv B^{\phi}_{K^+K^-}$ and $B_0\equiv B^{\phi}_{K_SK_L}$ in Table~\ref{tab:br} are varied jointly with their counterparts in the channel sum. The remaining partial width is constant over the fit interval. For the three-pion channel we set $P_{3\pi}=1$ and allow the background to absorb smooth energy dependence. The model omits the detailed $\rho\pi$ three-body phase space, additional Coulomb corrections, beam-energy calibration shifts, and beam-energy smearing. 

To compare the model with each measurement, we first express the prediction in the convention of the published cross section. For a Born measurement the prediction is $f_c^{\rm fit}(E)$ and for a dressed measurement it is $f_c^{\rm fit}(E)V(E^2)$. For a bin with edges $E_i^-$ and $E_i^+$ and width $\Delta E_i=E_i^+-E_i^-$, we use the bin average
\begin{equation}
 \mu_i=\frac{1}{\Delta E_i}\int_{E_i^-}^{E_i^+}dE\,
 \begin{cases}f_c^{\rm fit}(E)V(E^2),&\text{dressed},\\
 f_c^{\rm fit}(E),&\text{Born}.
 \end{cases}\label{eq:bin}
\end{equation}
We minimize $\chi^2=(\boldsymbol\mu-\boldsymbol y)^T C^{-1}(\boldsymbol\mu-\boldsymbol y)$, where $\boldsymbol y$ contains the measurements, $\boldsymbol\mu$ their point or bin predictions, and $C$ the adopted covariance matrix. For the BaBar charged-kaon bins, we use the published statistical covariance matrix and the nine tabulated systematic sources. The supplement does not specify the full unfolding or VP correlations. Since the dressed predictions depend on $V$, we repeat the fit at each VP iteration.

Figure~\ref{fig:phi_joint_fit} shows the peak region of the joint fit to the 386 measurements in the three channels. At the converged VP the fit gives $m=\phiFitMass\,\mathrm{MeV}$, $\Gamma_0=\phiFitWidth\,\mathrm{MeV}$ and $\chi^2=\phiFitChisq$ for 372 degrees of freedom. Some tension remains, and we retain the input errors without rescaling them by the goodness of fit. 
\begin{figure*}[t]
 \centering
 \includegraphics[width=\textwidth]{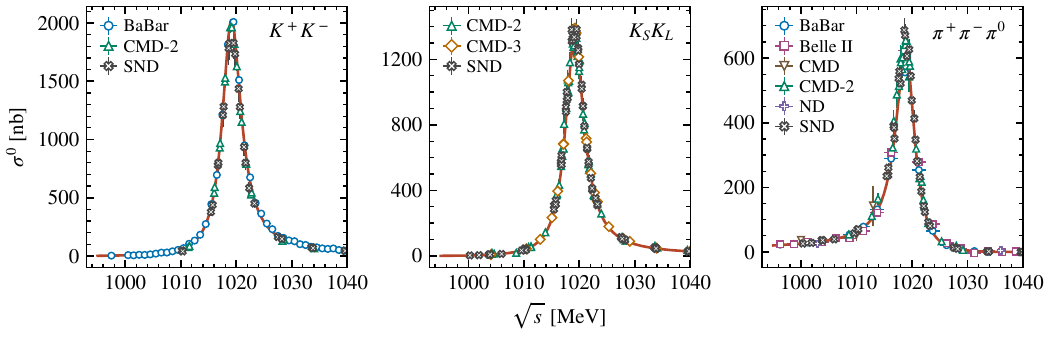}
 \caption{Born cross sections near the $\phi$. The solid curves show the joint fit of Eq.~\eqref{eq:phibw}. For display, dressed measurements are converted to the Born convention using the converged fit. For binned data the conversion uses the ratio of the bin-averaged Born and dressed predictions. }
 \label{fig:phi_joint_fit}
\end{figure*}

Near the peak, the fitted Born cross section joins the interpolated channel data on either side. For each of these channels, $\sigma_c^{\rm used}$ supplies the channel cross section $f_i$ in the sum of Sec.~\ref{app:bookkeeping},
\begin{equation}
 \sigma_c^{\rm used}(E)=w_c(E)\,f_c^{\rm fit}(E)
 +[1-w_c(E)]\,\sigma_c^{\rm orig}(E),
 \label{eq:phiblend}
\end{equation}
where $f_c^{\rm fit}(E)$ is the Born BW-plus-background cross section in Eq.~\eqref{eq:phibw}, and $\sigma_c^{\rm orig}$ is the channel reconstruction without the local resonance replacement. The nominal transition weight is
\begin{equation}
 \begin{aligned}
 w(E)&=w_3\!\left(\frac{E-1.000\GeV}{0.005\GeV}\right)
       w_3\!\left(\frac{1.050\GeV-E}{0.010\GeV}\right), \\
 w_3(x)&=\begin{cases}
 0,&x\leq0,\\
 x^2(3-2x),&0<x<1,\\
 1,&x\geq1.
 \end{cases}
 \end{aligned}\label{eq:phiweight}
\end{equation}
For $K_SK_L$ and $\pi^+\pi^-\pi^0$, $w_c=w$. The fit supplies the full cross section from $1.005$ to $1.040\GeV$, with smooth transitions to the interpolated data over $1.000$--$1.005\GeV$ and $1.040$--$1.050\GeV$. Data throughout the wider fit interval constrain the resonance parameters even when they lie outside the window in which the fit replaces the interpolated spectrum.

For $K^+K^-$, the first measurement used in the channel interpolation lies at $1.0102\GeV$~\cite{Achasov:2000am}. The BaBar data enter the local fit as bin averages~\cite{BaBar:2013jqz}. The single $K^+K^-$ point below $1\GeV$ in Fig.~\ref{fig:phi_joint_fit} represents the $0.995$--$1.000\GeV$ bin and is plotted at its center, $0.9975\GeV$. We use the fitted tail from the physical threshold $2m_{K^+}$ to $1.005\GeV$, and give the fit full weight wherever the interpolated spectrum is unavailable within the charged-kaon replacement region. Below $0.995\GeV$ this continuation is a model extrapolation. The first retained $K_SK_L$ measurement also lies above threshold, at $1.0003\GeV$~\cite{SND:2024kbi}. For that channel we apply the nominal transition weight without extending the fit to threshold. The same prescription governs the propagation of experimental and branching-fraction uncertainties and the dependence on $V$.

\endgroup

%% file: tables/low_inputs.tex
\begingroup\small\renewcommand{\arraystretch}{1.04}\setlength{\tabcolsep}{2.5pt}
\setlength{\LTcapwidth}{\columnwidth}
\begin{longtable}{@{}llccc@{}}
\caption{Low-energy exclusive measurements grouped by final state. $N_{\rm c}$ counts the central cross-section values used as input constraints. D denotes a dressed input and B a fixed Born input. }\label{tab:lowinputs}\\[0.774pt]
\toprule Exp. (year) & $\sqrt{s}$ [GeV] & $N_{\rm c}$ & Form & Ref.\\[0.774pt]\midrule\endfirsthead
\toprule Exp. (year) & $\sqrt{s}$ [GeV] & $N_{\rm c}$ & Form & Ref.\\[0.774pt]\midrule\endhead
\bottomrule\endfoot
\multicolumn{5}{@{}l}{\textbf{1.} $\pi^+\pi^-(\gamma)$}\\*[0.774pt]
CMD-2 (2005) & 1.2000--1.3800 & 19 & D & \cite{CMD-2:2005mvb} \\[0.774pt]
CMD-3 (2024) & 0.3270--1.1992 & 209 & D & \cite{CMD-3:2023alj} \\[0.774pt]
BaBar (2009, 2012) & 0.3050--1.9750 & 322 & B & \cite{BaBar:2009wpw,BaBar:2012bdw} \\[0.774pt]
DM2 (1989) & 1.3500--1.9750 & 14 & B & \cite{DM2:1988xqd} \\[0.774pt]
\multicolumn{5}{@{}l}{\textbf{2.} $\pi^+\pi^-\pi^0$}\\*[0.774pt]
BaBar (2021) & 0.6250--1.9875 & 150 & D & \cite{BABAR:2021cde} \\[0.774pt]
Belle II (2024) & 0.6300--1.9875 & 182 & D & \cite{Belle-II:2024msd} \\[0.774pt]
SND (2026) & 0.5602--1.1000 & 102 & D & \cite{SND:2026svo} \\[0.774pt]
CMD-2 (2003) & 0.7602--0.8101 & 13 & D & \cite{CMD-2:2003gqi} \\[0.774pt]
SND (2002) & 0.9800--1.3800 & 67 & D & \cite{Achasov:2002ud} \\[0.774pt]
SND (2003) & 0.6600--0.9700 & 49 & D & \cite{Achasov:2003ir} \\[0.774pt]
CMD-2 (1995) & 0.9940--1.0280 & 16 & D & \cite{Akhmetshin:1995vz} \\[0.774pt]
CMD-2 (1998) & 0.9940--1.0400 & 14 & D & \cite{Akhmetshin:1998se} \\[0.774pt]
ND (1991) & 0.6610--1.3790 & 41 & D & \cite{Dolinsky:1991vq} \\[0.774pt]
CMD (1989) & 0.8400--1.0130 & 7 & D & \cite{CMD-2:1989ldj} \\[0.774pt]
SND (2024) & 1.0750--1.9750 & 42 & D & \cite{Achasov:2024tfh} \\[0.774pt]
\multicolumn{5}{@{}l}{\textbf{3.} $\eta\gamma$}\\*[0.774pt]
CMD-2 (2001) & 0.6000--1.3540 & 45 & D & \cite{CMD-2:2001dnv} \\[0.774pt]
SND (2025) & 0.9802--1.0602 & 29 & D & \cite{SND:2025jrb} \\[0.774pt]
SND (2023) & 1.0750--1.9550 & 14 & D & \cite{SND:2023sur} \\[0.774pt]
CMD-2 (1995) & 1.0086--1.0280 & 15 & D & \cite{Akhmetshin:1995vz} \\[0.774pt]
SND (2000) & 0.9856--1.0392 & 14 & D & \cite{Achasov:2000zd} \\[0.774pt]
\multicolumn{5}{@{}l}{\textbf{4.} $\pi^0\gamma$}\\*[0.774pt]
SND (2016) & 0.6000--1.3500 & 62 & D & \cite{SND:2016drm} \\[0.774pt]
CMD-2 (2004) & 0.5999--1.3100 & 46 & D & \cite{CMD-2:2004ahv} \\[0.774pt]
SND (2000) & 0.9856--1.0392 & 14 & D & \cite{Achasov:2000zd} \\[0.774pt]
SND (2025) & 1.0003--1.0600 & 17 & D & \cite{Achasov:2025tyt} \\[0.774pt]
SND (2026) & 1.1000--1.9710 & 23 & D & \cite{SND:2026obp} \\[0.774pt]
SND (2018) & 1.0750--1.9260 & 11 & D & \cite{Achasov:2018ujw} \\[0.774pt]
\multicolumn{5}{@{}l}{\textbf{5.} $\omega(\pi^0\gamma)\pi^0$}\\*[0.774pt]
SND (2000) & 0.9200--1.3800 & 23 & D & \cite{Achasov:2000wy} \\[0.774pt]
SND (1999) & 0.9841--1.0600 & 15 & D & \cite{Achasov:1999wr} \\[0.774pt]
SND (2016) & 1.0470--1.9890 & 55 & D & \cite{Achasov:2016zvn} \\[0.774pt]
CMD-2 (2003) & 0.6000--0.9700 & 24 & D & \cite{CMD-2:2003mfj} \\[0.774pt]
CMD-2 (2003) & 0.9200--1.3800 & 26 & D & \cite{CMD-2:2003bgh} \\[0.774pt]
SND (2012) & 1.1000--1.9000 & 8 & D & \cite{Achasov:2012zza} \\[0.774pt]
\multicolumn{5}{@{}l}{\textbf{6.} $\omega\eta\pi^0$}\\*[0.774pt]
SND (2016) & 1.5500--1.9875 & 10 & D & \cite{Achasov:2016eyg} \\[0.774pt]
BaBar (2018) & 1.5250--1.9750 & 10 & D & \cite{BaBar:2018rkc} \\[0.774pt]
BaBar (2021) & 1.6250--1.9750 & 8 & D & \cite{BaBar:2021rki} \\[0.774pt]
CMD-3 (2026) & 1.8700--1.9400 & 5 & D & \cite{Akhmetshin:2026qgr} \\[0.774pt]
CMD-3 (2026) & 1.9400--1.9800 & 3 & D & \cite{Akhmetshin:2026qgr} \\[0.774pt]
CMD-3 (2026) & 1.5800--1.9080 & 33 & D & \cite{Akhmetshin:2026qgr} \\[0.774pt]
\multicolumn{5}{@{}l}{\textbf{7.} $\pi^+\pi^-2\pi^0$}\\*[0.774pt]
BaBar (2017) & 0.8500--1.9900 & 58 & D & \cite{BaBar:2017zmc} \\[0.774pt]
CMD-2 (1999) & 0.9800--1.3800 & 19 & D & \cite{CMD-2:1998gab} \\[0.774pt]
ND (1991) & 0.9100--1.3950 & 24 & D & \cite{Dolinsky:1991vq} \\[0.774pt]
\multicolumn{5}{@{}l}{\textbf{8.} $\pi^+\pi^-\pi^0\eta$}\\*[0.774pt]
CMD-3 (2017) & 1.3940--1.9890 & 39 & D & \cite{CMD-3:2017tgb} \\[0.774pt]
BaBar (2021) & 1.4250--1.9750 & 12 & D & \cite{BaBar:2021gyu} \\[0.774pt]
\multicolumn{5}{@{}l}{\textbf{9.} $\omega\eta$}\\*[0.774pt]
CMD-3 (2017) & 1.3940--1.9890 & 39 & D & \cite{CMD-3:2017tgb} \\[0.774pt]
SND (2016) & 1.3600--1.9700 & 13 & D & \cite{Achasov:2016qvd} \\[0.774pt]
BaBar (2021) & 1.4250--1.9750 & 12 & D & \cite{BaBar:2021gyu} \\[0.774pt]
\multicolumn{5}{@{}l}{\textbf{10.} $2\pi^+2\pi^-$}\\*[0.774pt]
BaBar (2012) & 0.6125--1.9875 & 56 & D & \cite{BaBar:2012sxt} \\[0.774pt]
CMD-2 (1999) & 0.6300--0.9700 & 11 & D & \cite{CMD-2:1999dof} \\[0.774pt]
CMD-2 (2000) & 0.9840--1.0600 & 16 & D & \cite{CMD-2:2000rfr} \\[0.774pt]
CMD-2 (2004) & 0.9800--1.3800 & 36 & D & \cite{CMD-2:2004vyr} \\[0.774pt]
CMD-3 (2017) & 0.9224--1.0599 & 22 & D & \cite{Akhmetshin:2016dtr} \\[0.774pt]
ND (1991) & 1.0050--1.3950 & 20 & D & \cite{Dolinsky:1991vq} \\[0.774pt]
CMD-3 (2017 scan) & 1.8200--1.9500 & 21 & D & \cite{CMD-3:2018kql} \\[0.774pt]
\multicolumn{5}{@{}l}{\textbf{11.} $2\pi^+2\pi^-\pi^0$}\\*[0.774pt]
BaBar (2007) & 1.0125--1.9875 & 40 & D & \cite{BaBar:2007qju} \\[0.774pt]
\multicolumn{5}{@{}l}{\textbf{12.} $\pi^+\pi^-3\pi^0$}\\*[0.774pt]
BaBar (2018) & 1.1250--1.9750 & 18 & D & \cite{BaBar:2018rkc} \\[0.774pt]
\multicolumn{5}{@{}l}{\textbf{13.} $\eta\pi^+\pi^-$}\\*[0.774pt]
SND (2014) & 1.2250--1.9780 & 32 & D & \cite{SND:2014rfi} \\[0.774pt]
CMD-2 (2000) & 1.2850--1.3800 & 6 & D & \cite{CMD-2:2000mlo} \\[0.774pt]
BaBar (2007) & 1.0250--1.9750 & 20 & D & \cite{BaBar:2007qju} \\[0.774pt]
BaBar (2018) & 1.1625--1.9875 & 33 & D & \cite{BaBar:2018erh} \\[0.774pt]
BaBar (2018) & 1.0750--1.9750 & 19 & D & \cite{BaBar:2018rkc} \\[0.774pt]
CMD-3 (2019) & 1.1243--1.9885 & 81 & D & \cite{Gribanov:2019qgw} \\[0.774pt]
ND (1991) & 1.0750--1.3750 & 5 & D & \cite{Dolinsky:1991vq} \\[0.774pt]
\multicolumn{5}{@{}l}{\textbf{14.} $\omega(3\pi)\pi^+\pi^-$}\\*[0.774pt]
BaBar (2007) & 1.1500--1.9750 & 34 & D & \cite{BaBar:2007qju} \\[0.774pt]
\multicolumn{5}{@{}l}{\textbf{15.} $2\pi^+2\pi^-2\pi^0$}\\*[0.774pt]
BaBar (2006) & 1.3125--1.9875 & 28 & D & \cite{BaBar:2006vzy} \\[0.774pt]
\multicolumn{5}{@{}l}{\textbf{16.} $3\pi^+3\pi^-$}\\*[0.774pt]
BaBar (2006) & 1.3125--1.9875 & 28 & D & \cite{BaBar:2006vzy} \\[0.774pt]
CMD-3 (2013) & 1.5000--1.9800 & 34 & D & \cite{CMD-3:2013nph} \\[0.774pt]
CMD-3 (2017 scan) & 1.5999--1.9825 & 26 & D & \cite{CMD-3:2018kql} \\[0.774pt]
\multicolumn{5}{@{}l}{\textbf{17.} $3\pi^+3\pi^-\pi^0$}\\*[0.774pt]
CMD-3 (2019) & 1.6400--1.9800 & 7 & D & \cite{CMD-3:2019ufp} \\[0.774pt]
\multicolumn{5}{@{}l}{\textbf{18.} $\pi^+\pi^-2\pi^0\eta$}\\*[0.774pt]
BaBar (2018) & 1.6250--1.9750 & 8 & D & \cite{BaBar:2018rkc} \\[0.774pt]
CMD-3 (2026) & 1.8700--1.9400 & 5 & D & \cite{Akhmetshin:2026qgr} \\[0.774pt]
CMD-3 (2026) & 1.9400--1.9800 & 3 & D & \cite{Akhmetshin:2026qgr} \\[0.774pt]
CMD-3 (2026) & 1.5800--1.9080 & 33 & D & \cite{Akhmetshin:2026qgr} \\[0.774pt]
\multicolumn{5}{@{}l}{\textbf{19.} $K^+K^-$}\\*[0.774pt]
CMD-2 (2008) & 1.0114--1.0341 & 21 & D & \cite{CMD-2:2008fsu} \\[0.774pt]
SND (2000) & 1.0102--1.0597 & 28 & D & \cite{Achasov:2000am} \\[0.774pt]
SND (2016) & 1.0470--1.9890 & 55 & D & \cite{Achasov:2016lbc} \\[0.774pt]
BaBar (2013) & 0.9950--1.0600 & 45 & B & \cite{BaBar:2013jqz} \\[0.774pt]
\multicolumn{5}{@{}l}{\textbf{20.} $K_SK_L$}\\*[0.774pt]
CMD-2 (2002) & 1.0500--1.3680 & 22 & D & \cite{Akhmetshin:2002vj} \\[0.774pt]
CMD-2 (2003) & 1.0042--1.0395 & 44 & D & \cite{CMD-2:2003gqi} \\[0.774pt]
CMD-3 (2016) & 1.0041--1.0599 & 25 & D & \cite{CMD-3:2016nhy} \\[0.774pt]
SND (2000, $\pi^+\pi^-$) & 1.0037--1.0597 & 30 & D & \cite{Achasov:2000am} \\[0.774pt]
SND (2000, $\pi^0\pi^0$) & 1.0037--1.0597 & 30 & D & \cite{Achasov:2000am} \\[0.774pt]
BaBar (2014) & 1.0800--1.9600 & 23 & D & \cite{BaBar:2014uwz} \\[0.774pt]
SND (2024) & 1.0003--1.1000 & 18 & D & \cite{SND:2024kbi} \\[0.774pt]
CMD-2 (1995) & 1.0086--1.0280 & 15 & D & \cite{Akhmetshin:1995vz} \\[0.774pt]
\multicolumn{5}{@{}l}{\textbf{21.} $K^+K^-\pi^0$}\\*[0.774pt]
SND (2020) & 1.2770--1.9850 & 26 & D & \cite{SND:2020qmb} \\[0.774pt]
BaBar (2008) & 1.3700--1.9900 & 32 & D & \cite{BaBar:2007ceh} \\[0.774pt]
SND (2020) & 1.4500--1.9250 & 10 & D & \cite{SND:2020qmb} \\[0.774pt]
\multicolumn{5}{@{}l}{\textbf{22.} $K_SK^\pm\pi^\mp$}\\*[0.774pt]
BaBar (2008) & 1.2600--1.9900 & 35 & D & \cite{BaBar:2007ceh} \\[0.774pt]
\multicolumn{5}{@{}l}{\textbf{23.} $K_SK_L\pi^0$}\\*[0.774pt]
BaBar (2017) & 1.4250--1.9750 & 12 & D & \cite{BaBar:2017nrz} \\[0.774pt]
\multicolumn{5}{@{}l}{\textbf{24.} $K_SK_S\pi^+\pi^-$}\\*[0.774pt]
BaBar (2014) & 1.6300--1.9800 & 8 & D & \cite{BaBar:2014uwz} \\[0.774pt]
CMD-3 (2019) & 1.6400--1.9800 & 7 & D & \cite{CMD-3:2019cvx} \\[0.774pt]
\multicolumn{5}{@{}l}{\textbf{25.} $K_SK_L\pi^+\pi^-$}\\*[0.774pt]
BaBar (2014) & 1.4250--1.9750 & 12 & D & \cite{BaBar:2014uwz} \\[0.774pt]
\multicolumn{5}{@{}l}{\textbf{26.} $K_SK_L\pi^0\pi^0$}\\*[0.774pt]
BaBar (2017) & 1.3500--1.9500 & 7 & D & \cite{BaBar:2017nrz} \\[0.774pt]
\multicolumn{5}{@{}l}{\textbf{27.} $K_SK^\pm\pi^\mp\pi^0$}\\*[0.774pt]
BaBar (2017) & 1.5100--1.9900 & 25 & D & \cite{BaBar:2017pkz} \\[0.774pt]
\multicolumn{5}{@{}l}{\textbf{28.} $K^+K^-\pi^+\pi^-$}\\*[0.774pt]
BaBar (2012) & 1.4125--1.9875 & 24 & D & \cite{BaBar:2011btv} \\[0.774pt]
CMD-3 (2016) & 1.4349--1.9886 & 35 & D & \cite{Shemyakin:2015cba} \\[0.774pt]
CMD-3 (2017 scan) & 1.6499--1.9797 & 25 & D & \cite{CMD-3:2018kql} \\[0.774pt]
\multicolumn{5}{@{}l}{\textbf{29.} $K^+K^-\pi^0\pi^0$}\\*[0.774pt]
BaBar (2012) & 1.5000--1.9800 & 13 & D & \cite{BaBar:2011btv} \\[0.774pt]
\multicolumn{5}{@{}l}{\textbf{30.} $K^+K^-\pi^+\pi^-\pi^0$}\\*[0.774pt]
BaBar (2007) & 1.6125--1.9875 & 16 & D & \cite{BaBar:2007qju} \\[0.774pt]
\multicolumn{5}{@{}l}{\textbf{31.} $K_SK_L\eta$}\\*[0.774pt]
BaBar (2017) & 1.5750--1.9750 & 9 & D & \cite{BaBar:2017nrz} \\[0.774pt]
\multicolumn{5}{@{}l}{\textbf{32.} $\phi\eta$}\\*[0.774pt]
BaBar (2008) & 1.5700--1.9900 & 22 & D & \cite{BaBar:2007ceh} \\[0.774pt]
BaBar (2007) & 1.5600--1.9600 & 11 & D & \cite{BaBar:2007qju} \\[0.774pt]
CMD-3 (2019) & 1.5940--1.9780 & 17 & D & \cite{Ivanov:2019crp} \\[0.774pt]
CMD-3 (2019) & 1.5950--1.9880 & 12 & D & \cite{Ivanov:2019crp} \\[0.774pt]
CMD-3 (2019) & 1.6020--1.9830 & 26 & D & \cite{Ivanov:2019crp} \\[0.774pt]
BaBar (2022) & 1.5250--1.9750 & 10 & D & \cite{BaBar:2022ahi} \\[0.774pt]
\multicolumn{5}{@{}l}{\textbf{33.} $p\bar p$}\\*[0.774pt]
BaBar (2013) & 1.8890--1.9880 & 5 & D & \cite{BaBar:2013ves} \\[0.774pt]
CMD-3 (2015) & 1.9000--1.9800 & 8 & D & \cite{CMD-3:2015fvi} \\[0.774pt]
CMD-3 (2017 scan) & 1.9210--1.9825 & 4 & D & \cite{CMD-3:2018kql} \\[0.774pt]
CMD-3 (2015 stopped) & 1.8900--1.9000 & 2 & D & \cite{CMD-3:2015fvi} \\[0.774pt]
\multicolumn{5}{@{}l}{\textbf{34.} $n\bar n$}\\*[0.774pt]
SND (2024) & 1.8798--1.9080 & 13 & D & \cite{Achasov:2024pbk} \\[0.774pt]
SND (2023) & 1.8910--1.9808 & 7 & D & \cite{SND:2023fos} \\[0.774pt]
SND (2022) & 1.8842--1.9828 & 13 & D & \cite{SND:2022wdb,Achasov:2014ncd} \\[0.774pt]
FENICE & 1.9000--1.9200 & 1 & D & \cite{Antonelli:1998fv} \\[0.774pt]
\multicolumn{5}{@{}l}{\textbf{35.} $\pi^+\pi^-4\pi^0$}\\*[0.774pt]
BaBar (2021) & 1.4250--1.9750 & 12 & D & \cite{BaBar:2021gyu} \\[0.774pt]
\multicolumn{5}{@{}l}{\textbf{36.} $K_SK^\pm\pi^\mp2\pi^0$}\\*[0.774pt]
BaBar (2022) & 1.8750--1.9750 & 3 & D & \cite{BaBar:2022ahi} \\[0.774pt]
\multicolumn{5}{@{}l}{\textbf{37.} $K_SK^\pm\pi^\mp\pi^+\pi^-$}\\*[0.774pt]
BaBar (2022) & 1.7750--1.9750 & 5 & D & \cite{BaBar:2022ahi} \\[0.774pt]
CMD-3 (2022) & 1.6400--1.9775 & 7 & D & \cite{CMD-3:2022qhm} \\[0.774pt]
CMD-3 (2022) & 1.8700--1.9800 & 7 & D & \cite{CMD-3:2022qhm} \\[0.774pt]
\multicolumn{5}{@{}l}{\textbf{38.} $K^+K^-3\pi^0$}\\*[0.774pt]
BaBar (2022) & 1.5250--1.9750 & 10 & D & \cite{BaBar:2022ahi} \\[0.774pt]
\multicolumn{5}{@{}l}{\textbf{39.} $K^+K^-\eta$}\\*[0.774pt]
BaBar (2022) & 1.5250--1.9750 & 10 & D & \cite{BaBar:2022ahi} \\[0.774pt]
\multicolumn{5}{@{}l}{\textbf{40.} $2\pi^+2\pi^-3\pi^0$}\\*[0.774pt]
BaBar (2021) & 1.5750--1.9750 & 9 & D & \cite{BaBar:2021rki} \\[0.774pt]
\end{longtable}\endgroup

%% file: tables/low_parameters.tex
\begin{table}[t]\centering\small
\caption{Branching fractions used in the low-energy channel sum. Parentheses give the uncertainty in the last digits from PDG~\cite{ParticleDataGroup:2026mpi}. For asymmetric PDG branching-fraction errors we use the larger uncertainty. Each branching fraction is shared across channels, and distinct branching fractions are treated as independent.}\label{tab:br}
\begin{tabular*}{\columnwidth}{@{\extracolsep{\fill}}lr@{}}\toprule
Decay mode & Branching fraction \\\midrule
$\mathcal{B}(\omega\to\pi^+\pi^-\pi^0)$ & $0.8925(65)$ \\
$\mathcal{B}(\omega\to\pi^+\pi^-)$ & $0.0153(12)$ \\
$\mathcal{B}(\omega\to\pi^0\gamma)$ & $0.0833(25)$ \\
$\mathcal{B}(\eta\to\pi^+\pi^-\pi^0)$ & $0.2302(25)$ \\
$\mathcal{B}(\eta\to3\pi^0)$ & $0.3256(21)$ \\
$\mathcal{B}(\phi\to K^+K^-)$ & $0.5011(55)$ \\
$\mathcal{B}(\phi\to K_SK_L)$ & $0.3363(40)$ \\
$\mathcal{B}(\phi\to\pi^+\pi^-\pi^0)$ & $0.1469(40)$ \\
$\mathcal{B}(\phi\to\pi^+\pi^-)$ & $9.5(19)\times10^{-5}$ \\
$\mathcal{B}(\phi\to\omega\pi^0)$ & $4.73(53)\times10^{-5}$ \\
\bottomrule\end{tabular*}\end{table}

%% file: appendix_charm.tex
\section{Inclusive and charm-region measurements}\label{app:charm}
\subsection{Inclusive Born input from $2$ to $3.7\GeV$}\label{app:middle}
The fit includes the 14 inclusive BESIII points~\cite{BESIII:2021wib}, the 12 inclusive KEDR points below $3.0767\GeV$, and the nine KEDR points quoted as $R_{uds}$ at higher energies~\cite{KEDR:2018hhr}. For each KEDR energy we use one published observable. The fit minimizes the correlated $\chi^2$ for these 35 measurements against the corresponding total or continuum prediction of Appendix~\ref{app:narrowmatching}.

The 19 interior KEDR energies serve as free continuum nodes. We interpolate the continuum cross section, or equivalently $R_{uds}(s)/s$, linearly in $s$. At the exterior nodes the low-energy reconstruction fixes the value at $1.937\GeV$, and the charm-region light-quark background fixes $R_{uds}=2.139$ at $3.7194\GeV$. This fit supplies the continuum on the global grid for $2\leq E<3.7\GeV$.

For KEDR we combine independent statistical errors with the published systematic correlations. For BESIII we treat selection, QED-background and beam-background errors as independent between energies. Each luminosity, trigger, signal-model and ISR source is fully correlated across energies. We rescale the systematic covariance to the published marginal errors and treat the two experiments as independent.

\subsection{Reconstruction of the charm-region cross section}\label{app:charmduplicate}
Table~\ref{tab:opencharm} collects the information on the open-charm meson measurements and the inclusive endpoint anchor at $5\GeV$. BESIII averages the single-meson yields for each tag and its charge conjugate~\cite{BESIII:2026pgr}. In terms of the corresponding inclusive single-particle cross sections, the open-charm meson event cross section is
\begin{equation}
 \sigma_D=\sum_{H=D^0,D^+,D_s^+}
 \frac12\left(\sigma(HX)+\sigma(\bar H X)\right).
\end{equation}
Each meson-pair event contributes two single-meson entries before charge averaging. The published charge averages therefore enter the sum directly. BESIII applies a common ISR correction to the summed yield. We use this published total in the dressed convention and obtain $R_D=U(s)\sigma_D^{\rm dressed}/\sigma^0_{\mu\mu}$ with our iterated VP correction. 
The exclusive $D^0\bar D^0+D^+D^-$ reconstruction extends through $3.8632\GeV$. Its 34 neutral and 32 charged measurements generate 38 nodes: 34 distinct measured energies and four auxiliary boundary/threshold nodes. These are interleaved with 150 inclusive $R_D$ observations from $3.8077$ to $4.9509\GeV$. In the overlap, the exclusive and inclusive measurements constrain a single meson cross section. The dressed cross section is connected linearly between the ordered nodes.

The exclusive statistical errors and separate fully correlated normalization sources of $3.22\%$ (neutral) and $3.17\%$ (charged) propagate through charge-state interpolation and summation. The two normalization sources and the low--high measurement blocks are treated as independent. Each charge state vanishes below its own threshold, and connects linearly from threshold to its first observation. Two inclusive observations share an energy. Combining repeated measurements with BLUE and the full inclusive covariance gives 149 distinct inclusive nodes and hence 187 nodes in the combined meson spectrum.

\input{tables/open_charm.tex}

Open-charm baryons are separate exclusive contributions: $\Lambda_c^+\bar\Lambda_c^-$ and $\Lambda_c\bar\Lambda_c(2595,2625)+\mathrm{c.c.}$ For $\Lambda_c^+\bar\Lambda_c^-$ we use the BESIII cross sections in Ref.~\cite{BESIII:2023rwv}, including the three near-threshold measurements at $4.5745$, $4.5780$ and $4.5880\GeV$. The other selected channels are hidden-charm final states, including radiative transitions. We apply the channel and energy selection and exclude superseded measurements and two $\omega\chi_{c0}$ records with unresolved sample overlap. Only measurements with central values enter the exclusive charm reconstruction. Table~\ref{tab:charminputs} lists the 682 retained measurements, grouped by final state.

\input{tables/charm_inputs}

For matched BESIII running samples, we use the scan energies of Table~I of Ref.~\cite{BESIII:2026pgr}. The exclusive $D\bar D$ points retain the energies of Ref.~\cite{Husken:2024hmi}. Within a channel, a reanalysis of the same running sample replaces the earlier result. For four channels we combine independent samples from different publications into a single set of interpolation points for each channel. For $\omega\chi_{c0}$, $K^+K^-J/\psi$, and $\Lambda_c^+\bar\Lambda_c^-$, the inputs from different publications are all in dressed form. We interpolate the dressed cross section and remove VP at the energy where the cross section is required. For $\eta\psi(2S)$, the inputs include both dressed and fixed Born cross sections. We therefore remove VP from each dressed measurement at its own energy before interpolating the Born cross section.

For each of the two measured $\gamma X(3872)$ decay modes, we use the published product of the production cross section and the branching fraction for the observed $X$ decay. For $\omega X(3872)$, we multiply the production cross section by $f_{\mathrm{nonD}}$ to remove the two open-charm decay modes already represented in the open-charm meson contribution. Table~1 of Ref.~\cite{Ji:2025hjw} gives branching fractions of $0.41^{+0.03}_{-0.04}$ for $D^0\bar D^0\pi^0$ and $0.22\pm0.02$ for $D^0\bar D^0\gamma$. Assigning all remaining decays to the non-$D$ contribution gives $f_{\mathrm{nonD}}=0.37^{+0.05}_{-0.04}$. With zero covariance assumed, the two branching-fraction errors add in quadrature on each side. For the propagated covariance we use the mean of the upper and lower errors as one common uncertainty across the nine energies, independent of the published production normalization.

For the exclusive data we use the published breakdown into common and energy-dependent errors when available. For example, BESIII quotes a common $5.1\%$ uncertainty for $K^+K^-J/\psi$~\cite{BESIII:2022joj} and tabulates individual systematic sources for $\eta J/\psi$~\cite{BESIII:2023tll}. For the main $\Lambda_c^+\bar\Lambda_c^-$ scan we treat the double-tag normalization, VP correction and luminosity as common across energies~\cite{BESIII:2023rwv}. We preserve the quoted systematic variance of the charge average at each energy. Where only statistical and systematic errors are available, we use the same convention as for the low-energy datasets. Between distinct exclusive datasets, and between these datasets and the inclusive meson input, we set the experimental cross-covariances to zero. Thus possible common luminosity and decay-normalization errors across these inputs are unquantified even when they use the same running sample.

Where a charge mode is unmeasured, we use the following fixed relations to infer its contribution from a measured partner. For $\pi\pi\psi(2S)$, measured charge modes take priority. Where only neutral data exist, we take the unmeasured charged cross section to be twice the neutral one. Where only charged data exist, the neutral completion is one half of the charged mode. Similarly, for $J/\psi$ and $h_c$, missing neutral dipion coverage is filled with one half of the measured charged cross section under the isoscalar assumption. For $J/\psi$ and $\psi(2S)$, we take the unmeasured $K_LK_L$ rate equal to the corresponding $K_SK_S$ rate, neglecting kaon $CP$ violation. For isoscalar $K\bar K\pi J/\psi$, each of the $K^+K^-\pi^0$ and $K^0\bar K^0\pi^0$ modes contributes one quarter of the measured $K^0K^-\pi^++\mathrm{c.c.}$ rate. Each inferred contribution shares the uncertainty of its measured source.

\begin{figure}[t]
 \centering
 \includegraphics[width=\linewidth]{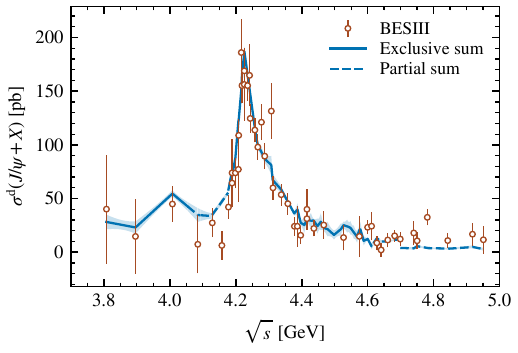}
 \caption{Dressed cross section for prompt $J/\psi+X$ production. The BESIII error bars combine statistical and systematic uncertainties in quadrature~\cite{BESIII:2024oqi}. The solid curve shows the exclusive sum where all selected channels above threshold have data for interpolation. Dashed segments sum the available channels elsewhere. The bands propagate the uncertainties of the included channels, accounting for correlations between measured and inferred charge modes.}
 \label{fig:promptJpsi}
\end{figure}

Figure~\ref{fig:promptJpsi} compares the sum of selected exclusive dressed cross sections with the inclusive prompt $J/\psi+X$ measurement from BESIII~\cite{BESIII:2024oqi}. BESIII subtracts ISR return and feed-down from $\psi(2S)$ and $\chi_{c1,2}$. We sum the channels in which the $J/\psi$ is accompanied by $\pi^+\pi^-$, $\pi^0\pi^0$, $\eta$, $\eta'$, $K^+K^-$, $K_SK_S$, or $K_LK_L$, with the neutral-kaon relation given above. This sum reproduces the prominent peak near $4.23\GeV$. It covers only part of the inclusive final state: for example, the $\pi^0J/\psi$ channel and the fixed Born $K\bar K\pi J/\psi$ input are outside this dressed sum. The inclusive measurement enters only this comparison.

For $\pi\pi\psi_2(3823)$, the adopted BESIII input is the dressed product $T=\sigma^d(\pi^+\pi^-\psi_2)\mathcal B_1$ (supplemental Table~II of Ref.~\cite{BESIII:2022yga}). Here $\mathcal B_j=\mathcal B[\psi_2(3823)\to\gamma\chi_{cj}]$ for $j=1,2$. BESIII measures $\mathcal B_2/\mathcal B_1=0.28^{+0.14}_{-0.11}\pm0.02$~\cite{BESIII:2021qmo}. To infer the parent cross section, we assume that these two radiative decays saturate the width, $\mathcal B_1+\mathcal B_2=1$. Thus the charged parent is $1.28T$ and the charged-plus-inferred-neutral sum is $1.92T$. The branching-ratio source is common to all 20 measurements. The 8.8\% published systematic source is propagated after scaling. This completion is conditional on the branching-saturation assumption.

Above $4.9509\GeV$ we interpolate the total Born $R$ linearly in $E$ to the endpoint measured in the BESII six-point scan published in 2000~\cite{BES:1999wbx}, $R(5\GeV)=3.47\pm0.32_{\rm stat}\pm0.29_{\rm syst}$.

%% file: tables/open_charm.tex
\begin{table}[t]\centering\small\renewcommand{\arraystretch}{1.2}
\caption{Open-charm meson measurements and the inclusive anchor. Column definitions follow Table~\ref{tab:lowinputs}. }\label{tab:opencharm}
\begin{tabular*}{\columnwidth}{@{\extracolsep{\fill}}llccc@{}}
\toprule Exp. (year) & $\sqrt{s}$ [GeV] & $N_{\rm c}$ & Form & Ref. \\\midrule
\multicolumn{5}{@{}l}{$D^0\bar D^0$}\\*
BESIII (2017, 2024) & 3.7342--3.8632 & 34 & D & \cite{Julin:2017jcl,Husken:2024hmi} \\
\multicolumn{5}{@{}l}{$D^+D^-$}\\*
BESIII (2017, 2024) & 3.7447--3.8632 & 32 & D & \cite{Julin:2017jcl,Husken:2024hmi} \\
\multicolumn{5}{@{}l}{Inclusive open-charm mesons ($R_D$)}\\*
BESIII (2026) & 3.8077--4.9509 & 150 & D & \cite{BESIII:2026pgr} \\
\multicolumn{5}{@{}l}{Inclusive hadrons ($R$)}\\*
BESII (2000) & 5.0000 & 1 & B & \cite{BES:1999wbx} \\\bottomrule
\end{tabular*}
\end{table}

%% file: tables/charm_inputs.tex
\begingroup\small\renewcommand{\arraystretch}{1.06}\setlength{\tabcolsep}{3pt}
\setlength{\LTcapwidth}{\columnwidth}
\begin{longtable}{@{}l@{}l@{}c@{}c@{}c@{}}
\caption{Exclusive charm-region measurements grouped by final state.  Column definitions follow Table~\ref{tab:lowinputs}.}\label{tab:charminputs}\\[0.774pt]
\toprule \makebox[.29\columnwidth][l]{Exp. (year)} & \makebox[.30\columnwidth][l]{$\sqrt{s}$ [GeV]} & \makebox[.12\columnwidth]{$N_{\rm c}$} & \makebox[.12\columnwidth]{Form} & \makebox[.17\columnwidth]{Ref.}\\[0.774pt]\midrule\endfirsthead
\toprule \makebox[.29\columnwidth][l]{Exp. (year)} & \makebox[.30\columnwidth][l]{$\sqrt{s}$ [GeV]} & \makebox[.12\columnwidth]{$N_{\rm c}$} & \makebox[.12\columnwidth]{Form} & \makebox[.17\columnwidth]{Ref.}\\[0.774pt]\midrule\endhead
\bottomrule\endfoot
\multicolumn{5}{@{}l}{$\pi^+ \pi^- h_c$}\\*[0.774pt]
BESIII (2025) & 4.0076--4.9509 & 58 & D & \cite{BESIII:2025bce} \\[0.774pt]
\multicolumn{5}{@{}l}{$\pi^+ \pi^- J/\psi$}\\*[0.774pt]
BESIII (2022) & 3.8077--4.6988 & 50 & D & \cite{BESIII:2022qal} \\[0.774pt]
\multicolumn{5}{@{}l}{$\eta J/\psi$}\\*[0.774pt]
BESIII (2024) & 3.8077--4.9509 & 43 & D & \cite{BESIII:2023tll} \\[0.774pt]
\multicolumn{5}{@{}l}{$\pi^0 \pi^0 J/\psi$}\\*[0.774pt]
BESIII (2020) & 3.8077--4.5995 & 27 & D & \cite{BESIII:2020oph} \\[0.774pt]
\multicolumn{5}{@{}l}{$\pi^0 \pi^0 \psi(2S)$}\\*[0.774pt]
BESIII (2026) & 4.0854--4.9509 & 39 & D & \cite{BESIII:2026qhe} \\[0.774pt]
\multicolumn{5}{@{}l}{$\eta h_c$}\\*[0.774pt]
BESIII (2025) & 4.1285--4.5995 & 25 & D & \cite{BESIII:2024yqi} \\[0.774pt]
\multicolumn{5}{@{}l}{$\pi^+ \pi^- \psi(2S)$}\\*[0.774pt]
BESIII (2021) & 4.0076--4.6988 & 35 & D & \cite{BESIII:2021njb} \\[0.774pt]
\multicolumn{5}{@{}l}{$\omega \chi_{c0}$}\\*[0.774pt]
BESIII (2019) & 4.1780--4.2777 & 9 & D & \cite{BESIII:2019gjc} \\[0.774pt]
BESIII (2015) & 4.2077--4.3874 & 8 & D & \cite{BESIII:2014rja} \\[0.774pt]
\multicolumn{5}{@{}l}{$\pi^0 \pi^0 h_c$}\\*[0.774pt]
BESIII (2014) & 4.2263--4.3583 & 3 & D & \cite{BESIII:2014gnk} \\[0.774pt]
\multicolumn{5}{@{}l}{$K^+ K^- J/\psi$}\\*[0.774pt]
BESIII (2023) & 4.6119--4.9509 & 12 & D & \cite{BESIII:2023wqy} \\[0.774pt]
BESIII (2022) & 4.1285--4.5995 & 28 & D & \cite{BESIII:2022joj} \\[0.774pt]
\multicolumn{5}{@{}l}{$K_S K_S J/\psi$}\\*[0.774pt]
BESIII (2023) & 4.1285--4.9509 & 36 & D & \cite{BESIII:2022kcv} \\[0.774pt]
\multicolumn{5}{@{}l}{$\eta' J/\psi$}\\*[0.774pt]
BESIII (2020) & 4.1780--4.5995 & 14 & D & \cite{BESIII:2019nmu} \\[0.774pt]
\multicolumn{5}{@{}l}{$\eta \psi(2S)$}\\*[0.774pt]
BESIII (2024) & 4.2879--4.9509 & 18 & B & \cite{BESIII:2024jzt} \\[0.774pt]
BESIII (2021) & 4.2357--4.5995 & 14 & D & \cite{BESIII:2021fae} \\[0.774pt]
\multicolumn{5}{@{}l}{$\omega \chi_{c1}$}\\*[0.774pt]
BESIII (2024) & 4.3079--4.9509 & 25 & D & \cite{BESIII:2024jzg} \\[0.774pt]
\multicolumn{5}{@{}l}{$\omega \chi_{c2}$}\\*[0.774pt]
BESIII (2024) & 4.3583--4.9509 & 22 & D & \cite{BESIII:2024jzg} \\[0.774pt]
\multicolumn{5}{@{}l}{$\eta_c \pi^+ \pi^- \pi^0$}\\*[0.774pt]
BESIII (2021) & 4.1780--4.5995 & 6 & D & \cite{BESIII:2020tgt} \\[0.774pt]
\multicolumn{5}{@{}l}{$K_S K_S \psi(2S)$}\\*[0.774pt]
BESIII (2025) & 4.6819--4.9509 & 8 & D & \cite{BESIII:2024aya} \\[0.774pt]
\multicolumn{5}{@{}l}{$\eta' \psi(2S)$}\\*[0.774pt]
BESIII (2024) & 4.6612--4.9509 & 9 & D & \cite{BESIII:2024yhv} \\[0.774pt]
\multicolumn{5}{@{}l}{$\phi \chi_{c1}$}\\*[0.774pt]
BESIII (2023) & 4.5995--4.9509 & 13 & B & \cite{BESIII:2022wjl} \\[0.774pt]
\multicolumn{5}{@{}l}{$\phi \chi_{c2}$}\\*[0.774pt]
BESIII (2023) & 4.5995--4.9509 & 13 & B & \cite{BESIII:2022wjl} \\[0.774pt]
\multicolumn{5}{@{}l}{$K^0 K^- \pi^+ J/\psi + \mathrm{c.c.}$}\\*[0.774pt]
BESIII (2026) & 4.3964--4.9509 & 19 & B & \cite{BESIII:2025fvc} \\[0.774pt]
\multicolumn{5}{@{}l}{$\gamma \chi_{c1}$}\\*[0.774pt]
BESIII (2021) & 3.8077--4.5995 & 31 & D & \cite{BESIII:2021yal} \\[0.774pt]
\multicolumn{5}{@{}l}{$\gamma \chi_{c2}$}\\*[0.774pt]
BESIII (2021) & 3.8077--4.5995 & 31 & D & \cite{BESIII:2021yal} \\[0.774pt]
\multicolumn{5}{@{}l}{$\gamma X(3872)[\omega J/\psi]$}\\*[0.774pt]
BESIII (2019) & 4.0076--4.5995 & 15 & D & \cite{BESIII:2019qvy} \\[0.774pt]
\multicolumn{5}{@{}l}{$\gamma X(3872)[\pi^+\pi^-J/\psi]$}\\*[0.774pt]
BESIII (2019) & 4.0076--4.5995 & 15 & D & \cite{BESIII:2019qvy} \\[0.774pt]
\multicolumn{5}{@{}l}{$\omega X(3872)_{\mathrm{non}\text{-}D}$}\\*[0.774pt]
BESIII (2023) & 4.6612--4.9509 & 9 & D & \cite{BESIII:2022bse} \\[0.774pt]
\multicolumn{5}{@{}l}{$K^+ K^- \psi(2S)$}\\*[0.774pt]
BESIII (2024) & 4.6988--4.9509 & 7 & D & \cite{BESIII:2024vjf} \\[0.774pt]
\multicolumn{5}{@{}l}{$\pi^+ \pi^- \psi_2(3823)$}\\*[0.774pt]
BESIII (2022) & 4.2263--4.6988 & 20 & D & \cite{BESIII:2022yga} \\[0.774pt]
\multicolumn{5}{@{}l}{$\Lambda_c\bar\Lambda_c(2595)+\mathrm{c.c.}$}\\*[0.774pt]
BESIII (2024) & 4.9180--4.9509 & 2 & D & \cite{BESIII:2023eie} \\[0.774pt]
\multicolumn{5}{@{}l}{$\Lambda_c\bar\Lambda_c(2625)+\mathrm{c.c.}$}\\*[0.774pt]
BESIII (2024) & 4.9180--4.9509 & 2 & D & \cite{BESIII:2023eie} \\[0.774pt]
\multicolumn{5}{@{}l}{$\Lambda_c^+\bar\Lambda_c^-$}\\*[0.774pt]
BESIII (2023) & 4.5745--4.9509 & 16 & D & \cite{BESIII:2023rwv} \\[0.774pt]
\end{longtable}\endgroup

%% file: appendix_bottom.tex
\section{Bottom scans and the high-energy continuum}\label{app:bottom}
We combine the observed inclusive $e^+e^-\to b\bar b$ cross sections from the BaBar~\cite{BaBar:2008cmq} and Belle~\cite{Belle:2015aea} scans following Ref.~\cite{Dong:2020tdw}. This combination covers $10.55852$--$11.2062\GeV$, with a zero threshold node. The input cross sections retain each experiment's efficiency corrections, normalization and light-background subtraction. Writing $s_b$ for the squared open-bottom threshold energy and $H$ for the ISR radiator, we have
\begin{equation}
 \begin{aligned}
 \sigO_b(s)&=\int_0^{1-s_b/s}dx\,H(x,s)\sigD_b(s(1-x))~, \\
 \sigB_b(s)&=U(s)\sigD_b(s)~.
 \end{aligned}
\end{equation}
The radiator includes the soft exponent and terms through $\beta^2$, with $\beta=2\alpha[\ln(s/m_e^2)-1]/\pi$. A piecewise-linear-in-$s$ dressed spectrum defines a triangular response matrix. After smoothing the observed spectrum, we solve the triangular system once. The nonbottom four-flavor Born continuum enters after undressing. For the local restoration around threshold we also unfold the unsmoothed observed spectrum. The two results enter the Born-level combination described in Appendix~\ref{app:smoothing}.

The perturbative input uses the massless electromagnetic $R$ ratio of Eq.~(13) of Ref.~\cite{Baikov:2012zn}, including the vector singlet terms at orders $\alpha_s^3$ and $\alpha_s^4$, supplemented by the active-mass and virtual-heavy terms from the RHAD-based prescription~\cite{Harlander:2002ur}. The parameters are $\alpha_s(M_Z)=0.1180\pm0.0009$, $\overline m_c(\overline m_c)=1.2729\pm0.0045\GeV$ and $\overline m_b(\overline m_b)=4.186\pm0.006\GeV$. The reference scale for the running of $\alpha_s$ is $91.1879\GeV$, the renormalization scale is $\mu=E$, running is four-loop, and flavor matching is three-loop at the adopted mass thresholds. These three parameter errors are treated as independent. Scale and matching variations are not included in their Gaussian covariance.

Above $11.2062\GeV$, the spectrum switches to the interpolated five-flavor continuum. A local smoothing filter acts from $11.05$ to $12\GeV$ as described in Appendix~\ref{app:smoothing}. At $E_c=200\GeV$, the continuum is continued with constant $R_c=R(E_c)$, giving for $s<E_c^2$
\begin{equation}
 \Pi_{\rm tail}(s)=\frac{\alpha R_c}{3\pi}\ln(1-s/E_c^2)~.
\end{equation}
We propagate the uncertainty in $R_c$ with the constant-$R$ continuation held fixed.

%% file: appendix_checks.tex
\section{Numerical implementation}\label{app:checks}
\subsection{Smoothing the reconstructed spectrum}\label{app:smoothing}
Before evaluating the dispersion integral, we smooth the reconstructed cross sections as functions of $E=\sqrt{s}$. Table~\ref{tab:smoothing} gives the prescription in four steps. The same energy windows and weights apply at every VP iteration.

\emph{Regional fits.} The starting point is a local fit to each regional input. The input is the exclusive Born sum (including the fitted $\phi$) below $2\GeV$, the reconstructed continuum (including the light-quark background) in the charm region, and the observed bottom cross section before ISR unfolding in the bottom scan. Between $2$ and $3.7\GeV$ the correlated continuum fit supplies the spectrum directly. The unfolded bottom cross section is fixed to zero at threshold.

At each energy $E$, $P_d(h)$ gives the value of a local polynomial of degree $d$ fitted within $E\pm h$. An indented row changes the half-width $h$ of this fit. Inside that interval we use the smaller half-width. Moving outwards over a distance $t$ on either side, we return to the regional half-width. The weight of the smaller half-width is $(1+\cos\pi z)/2$, where $z=\min(D/t,1)$ and $D$ is the distance to the interval, taken as zero inside. The fit weights are $(1-|u|^3)^3\Delta E_j$ for $|u|<1$, with $u=(E_j-E)/h$. Here $\Delta E_j$ is half the distance between neighboring nodes or the adjacent spacing at an endpoint.

Two regional transitions mix the fitted values themselves. With $E$ in GeV, the low-energy fit replaces the input gradually from $0.330$ to $0.360$, with weight $w_3((E-0.330)/0.030)$. In the bottom scan the quadratic fit gives way to the linear fit from $10.670$ to $10.710$; the quadratic weight is $w_3((10.710-E)/0.040)$. Both transitions use the cubic weight $w_3$ defined in Eq.~\eqref{eq:phiweight}.

\emph{Local replacements.} In the second block we compute a Gaussian average $G(\sigma)$ directly from the same regional input used in the first block. In the third block we compute the listed local result from the unsmoothed total Born spectrum. For each row in these blocks we use the new result throughout the listed interval. Only in the two adjoining strips of width $t$ do we mix the two results according to
\begin{align*}
 S(E)&=(1-w)S_{\rm prev}(E)+wS_{\rm local}(E),\\
 w&=(1-z)^3(1+3z+6z^2).
\end{align*}
Thus $w=1$ inside the interval and $w=0$ at distance $t$ or greater. For example, $0.760\GeV$ uses the $G(1.2)$ average. At $0.771\GeV$, halfway across the lower transition of $Q(0.8)$, the Gaussian and curvature-corrected results have equal weight. At $0.780\GeV$ the curvature-corrected result fully replaces the Gaussian one. The intermediate $P_2(1.5)$ fit around the $\rho$ is omitted from the table because its entire window and both transitions lie inside the $G(1.2)$ interval.

For $G(\sigma)$ we average the piecewise-linear spectrum with the Gaussian kernel $e^{-u^2/2}$, where $u=(E'-E)/\sigma$. The curvature-corrected average $Q(\sigma)$ uses $(3-u^2)e^{-u^2/2}/2$ to preserve the local peak shape. Both kernels are truncated at $|u|=7$ and normalized over the available interval. The final block applies the same replacement rule to the joined total Born spectrum.

Below $2\GeV$ the grid includes the measurement energies, a $0.5\,\mathrm{MeV}$ mesh starting at $0.28\GeV$, and meshes of $0.1\,\mathrm{MeV}$ over $0.755$--$0.805$ and $0.995$--$1.045\GeV$. The charm grid has $1\,\mathrm{MeV}$ spacing from $3.700\GeV$, with additional nodes at $3.8077$ and $4.9509\GeV$. The observed bottom cross section is filtered on the scan grid.

\par\smallskip\noindent
\begin{minipage}{\columnwidth}
\makeatletter\def\@captype{table}\makeatother
\caption{Smoothing prescription in order of application. Energies are in GeV. Parentheses give the fit half-width $h$ or kernel width $\sigma$ in MeV. For each local replacement, the listed interval has full weight and $t$ gives the transition width on each side in MeV.}
\label{tab:smoothing}
\centering\footnotesize\setlength{\tabcolsep}{2pt}
\begin{tabular*}{\columnwidth}{@{\extracolsep{\fill}}lcc@{}}
\toprule
Energy interval & Filter & $t$ \\
\midrule
\multicolumn{3}{l}{Regional polynomial fits}\\
$0.28\le E<2$ & $P_2(12)$ & --- \\
\quad $0.990$--$1.050$ & $P_2(0.5)$ & 8 \\
$3.700$--$4.9509$ & $P_2(16)$ & --- \\
\quad $3.70$--$3.82$, $4.18$--$4.27$ & $P_2(6)$ & 12 \\
\quad $4.35$--$4.46$, $4.55$--$4.62$ & $P_2(6)$ & 12 \\
$10.55852$--$11.2062$ & $P_2(6)\to P_1(15)$\textsuperscript{a} & --- \\
\midrule
\multicolumn{3}{l}{Local replacements from the regional inputs}\\
$0.735$--$0.825$ & $G(1.2)$ & 15 \\
$4.300$--$4.640$ & $G(15)$ & 40 \\
$10.615$--$10.735$ & $G(8)$ & 15 \\
\midrule
\multicolumn{3}{l}{Local replacements from the unsmoothed Born sum}\\
$0.774$--$0.787$ & $Q(0.8)$ & 6 \\
$4.100$--$4.180$ & $G(12)$ & 20 \\
$4.225$--$4.265$ & $G(8)$ & 15 \\
$4.370$--$4.445$ & $Q(10)$ & 20 \\
$10.600$--$10.650$ & Unsmoothed & 15 \\
\midrule
\multicolumn{3}{l}{Final average of the joined total Born spectrum}\\
$11.090$--$11.960$ & $G(20)$ & 40 \\
\bottomrule
\end{tabular*}
\par\smallskip\noindent\makebox[\linewidth][l]{\textsuperscript{a}\,Transition over $10.670$--$10.710$ GeV.}
\end{minipage}\par\smallskip

The intervals where we filter the total Born spectrum lie outside the five narrow peaks, including the transition regions and the support of the averaging kernels. In these intervals the total contains only the tails of the five narrow states in addition to the regional spectrum. Subtracting the same analytic tails from the filtered total gives the continuum for the dispersion integral. For the bottom replacement we unfold the original observed data before applying the current VP correction and adding the background. Only the final average acts on the already joined Born spectrum. Its $40\,\mathrm{MeV}$ transitions give it support from $11.05$ to $12\GeV$. Here we supplement the spectral nodes with a $1\,\mathrm{MeV}$ mesh from $11$ to $12\GeV$.

As a local sensitivity check, we vary only the width of this final average and reevaluate the dispersion integral with the undressing factors held at their converged values. Changing $\sigma$ from $20$ to $15$ or $25\,\mathrm{MeV}$ gives maximum relative changes in $V$ of $9.5\times10^{-6}$ and $1.2\times10^{-5}$, respectively, on the evaluation grid from $11.05$ to $12\GeV$. The iteration tolerance in Sec.~\ref{sec:flow} refers to convergence for a fixed prescription. The quoted uncertainties are conditional on the filters and widths in Table~\ref{tab:smoothing}.

\subsection{Propagation of the input errors}\label{app:errors}
An experimental fluctuation changes both the spectrum and the VP correction used to construct it. To retain this feedback, write the continuum as $\sigma_{\rm cont}^0(\boldsymbol\theta,U)$, where the input vector $\boldsymbol\theta$ contains measurements and shared parameters. Its variation obeys
\begin{equation}
 \begin{aligned}
 \delta\sigma_{\rm cont}^0&=\partial_{\boldsymbol\theta}\sigma_{\rm cont}^0\,\delta\boldsymbol\theta+
 \partial_U\sigma_{\rm cont}^0\,\delta U~, \\
 \delta U&=-2\operatorname{Re}[(1-\Pi)^*\delta\Pi]~.
 \end{aligned}
\end{equation}
We solve these relations together with the variation of the dispersion integral, including the explicit narrow-state and tail responses. The derivatives include the VP dependence of the combination weights and of the joint $\phi$ fit. For each input variation we obtain $\delta V=-V^2\delta U$. Writing $J_{ij}=dV(s_i)/d\theta_j$ for the resulting response and $C_{\boldsymbol\theta}$ for the input covariance, the linear covariance of the tabulated factors is $J C_{\boldsymbol\theta} J^T$. The inputs include a common residual FSR uncertainty of $1\%$ within each of 62 charged multihadron measurement groups.

This step requires differentiating the five pole and residue conditions together with the correlated continuum fit. In this way an input variation changes the continuum, the bare resonance parameters and the VP correction coherently. For the dispersion integrals we project the integration weights onto these same \matchedDirections{} independent input directions and add the resulting responses in quadrature. Correlations across energies and between the explicit resonances and the continuum thus enter each integral.

At a fixed energy near a narrow peak, a mass fluctuation can produce an asymmetric distribution of $R$ or $V$. We use 2048 scrambled Sobol draws~\cite{Sobol1967,Owen1998} for the joint input variations, propagate each draw through the coupled response, and evaluate the nonlinear $R$, $\Pi$ and $V$ over the full grid. The curves show the solution for the nominal inputs. The pointwise bands span the 16th to 84th percentiles and need not contain the nominal value near a narrow peak. The intervals are conditional on the channel coverage, electronic-width convention, smoothing, perturbative prescription and adopted input correlations.